\documentclass[preprint,aps,amsmath,nofootinbib]{revtex4-1}
\usepackage{graphicx,array,dcolumn}
\usepackage{calc,tabularx, epsfig,mathrsfs}
\usepackage{hyperref}

\usepackage{amsmath,verbatim,enumerate}
\usepackage{amssymb}
\usepackage{wasysym}
\usepackage{tikz}
\usepackage{listings}
\usepackage{xcolor}
\usepackage{subfigure}
\usepackage{subcaption}
\usepackage[percent]{overpic} 
\usepackage{multirow}
\usepackage{xspace}
\usepackage{mathrsfs}
\usepackage{slashed}
\usepackage{mathtools}
\usepackage{cancel}
\usepackage[justification=raggedright,singlelinecheck=off]{caption}
\usepackage{booktabs}
\usepackage{pgfplots}
\pgfplotsset{compat=1.18}
\allowdisplaybreaks[1]
\usepackage{cleveref}

\crefname{theorem}{Theorem}{Theorems}
\crefname{proposition}{Proposition}{Propositions}
\newlength{\figurewidth}
\newcommand{\beq}{\begin{equation}}
\newcommand{\eeq}{\end{equation}}
\newcommand{\bea}{\begin{eqnarray}}
\newcommand{\eea}{\end{eqnarray}}
\newcommand{\ba}{\begin{array}}
\newcommand{\ea}{\end{array}}

\newcommand{\mn}{{\mu\nu}}

\newcommand{\pt}{\partial}

\crefname{conjecture}{Conjecture}{Conjectures}
\newcommand{\Tr}{\operatorname{tr}}
\newcommand{\dd}{\mathrm{d}}
\newcommand{\ii}{\mathrm{i}}
\newcommand{\ee}{\mathrm{e}}
\newcommand{\vt}{\vartheta_f}
\newcommand{\kap}{\kappa}
\newcommand{\Mp}{M_{\rm Pl}}
\newcommand{\Disc}{\operatorname{Disc}}

\newcommand{\AL}{\mathsf{AL}}
\newcommand{\g}{\gamma}
\newcommand{\ep}{\epsilon}

\newcommand{\Lam}{\Lambda}

\newcommand{\Db}{\bar D}
\newcommand{\qb}{\bar q}
\newcommand{\X}{\mathsf X}

\newcommand{\Lc}{\mathcal L}

\newcommand{\Ka}{\mathfrak K}
\newcommand{\sfe}{\mathsf e}
\newcommand{\CNB}{\mathcal C_{\rm NB}}
\newcommand{\re}{\operatorname{Re}}
\newcommand{\im}{\operatorname{Im}}
\renewcommand{\arraystretch}{1.3}

\makeatother
\begin{document}
%
\title{
No-boundary graviton correlators and unitarity
}
\setlength{\figurewidth}{\columnwidth}
%

\author{Shubhashis Mallik} 
\email{shubhashism@iisc.ac.in}

\author{Gaurav Narain}
\email{gnarain@iisc.ac.in}

\affiliation{
Center for High Energy Physics, Indian Institute of Science,
C V Raman Road, Bangalore 560012, India.
\vspace{10mm}
}

\vspace{20mm}

\begin{abstract}
We compute the tree-level wave function coefficients through quartic order of transverse-traceless gravitons on the complex no-boundary saddles of Einstein gravity with $S^3$ spatial sections and a fixed final three-geometry. In the Lorentzian formulation, the scale factor and the fluctuations are integrated over, and the lapse integration runs along the real line. Expanding the action to quartic order and solving the second-order constraints, the tree expansion organizes into a set of Feynman rules on a complex time contour. The $\ii\epsilon$ is not imposed: the imaginary initial momentum starts each saddle on a regular Euclidean cap, which prepares the state at the throat for unitary Lorentzian evolution. Antilinearity, Hermitian analyticity and south-pole regularity then yield the cosmological optical theorem at the saddle. At the Hartle--Hawking saddles, every coefficient is a rational function of $\ee^{2\ii\vartheta_f}$, where $\vartheta_f$ is the conformal time of the final slice. At finite curvature, the poles sit at negative integer angular momenta, and in the flat limit they merge into the total-energy poles, recovering the graviton bispectrum and trispectrum. These poles have their origin at the south pole of the Euclidean hemisphere. Integrating over the lapse and the scale factor adds a homogeneous channel at quartic order, required by the Wheeler--DeWitt equation. Selecting the relevant saddles requires complexifying Newton's constant, which affects the optical relations, and graviton normalizability bounds the rotation angle. Finally, we compute the cosmological correlators by summing over the two relevant complex saddles and recover the standard relation to the wave-function coefficients once a few tensor levels have left the horizon.
\end{abstract}

\maketitle
\tableofcontents
\section{Introduction}
\label{sec:intro}

The no-boundary wave function ~\cite{Hartle:1983ai} is the best-studied proposal for the quantum state of a closed universe with a positive cosmological constant. Computing cosmological correlators on such a state is of great observational importance. In the standard literature, these are computed in the flat slicing of the de-sitter space and with the appropriate choice of vacuum dictated by some $i\epsilon$ prescription. In such scenarios, the graviton three-point and four-point functions for Einstein gravity are well known ~\cite{Maldacena:2002vr, Maldacena:2011nz, Bonifacio:2022vwa, Fu:2015vja}. On closed slices, only the Gaussian fluctuation is well understood ~\cite{Higuchi:2002sc, Halliwell:1984eu}, and interacting correlators on the complex saddles have so far been studied only for a conformally coupled scalar test field on a fixed background ~\cite{Mondal:2026kinematic}. In a closed universe, gravitational constraints play nontrivial roles and force physical states and observables to be de Sitter-invariant. This changes the meaning of cosmological correlators in a closed universe \cite{Chakraborty:2025izq, Chakraborty:2023yed}.

In the present work we formulate the computation of cosmological correlators in the Lorentzian formulation of the gravitational path integral, \cite{Feldbrugge:2017kzv, Matsui:2023hei, DiazDorronsoro:2017hti,DiTucci:2019bui,Honda:2024hdr,Honda:2026wsl,Yamada:2025rld,Mondal:2023cxx,Honda:2024aro}, where the choice of vacuum or the $i\epsilon$ prescription is an output of the path integral. The vacuum is fixed by suitable initial boundary condition imposed on the path integral. The saddles that dominate the path integral are complex. Each consists of a Euclidean cap followed by Lorentzian evolution in global de~Sitter space; see ~\cite{Maldacena:2024uhs,Lehners:2023yrj} for a review of the no-boundary proposal. At the Gaussian level these geometries are well understood: the tensor fluctuations and their one-loop determinants have been characterized for several boundary conditions ~\cite{Ailiga:2023wzl, Ailiga:2024mmt,Ailiga:2024wdx,Mallik:2026iai,Ailiga:2026vlu}, and their allowability in the sense of Kontsevich and Segal has been studied ~\cite{Kontsevich:2021dmb,Witten:2021nzp,Hertog:2023vot,Ailiga:2025resolving}.

The Feynman rules for the wave function and the cosmological optical relation among the wave function coefficients ~\cite{Goodhew:2020hob, Goodhew:2021oqg, Melville:2021lst, Meltzer:2021zin}, are derived for fields on a real Lorentzian background with unitary time evolution; where $i\epsilon$ carried by the external energies. When the $\ii\epsilon$ is instead built into the time contour, the evolution operator is not unitary at finite $\epsilon$, and the optical relations have to be recovered by other means \cite{Goodhew:2024eup, Albayrak:2023hie, Baumgart:2020oby}. On a complex saddle the time contour is itself complex, and its Euclidean part does not describe unitary evolution at all. Whether the optical relations hold on such a geometry, and which properties of the no-boundary state replace the ingredients of the flat-slicing derivation, is a sharp question that explicit coefficients can answer; for related discussions of unitarity and positivity in de~Sitter space \cite{DiPietro:2021sjt, Chakraborty:2025positivity}.

In this work, we consider the following metric ansatz
\begin{equation}
\label{eq:metric_ansatz}
\dd s^2=-\frac{N(t)^2}{q(t)}(1+\alpha)^2\dd t^2+q(t)\,\rho_{ik}\big(\ee^{h}\big)^k{}_j(\dd x^i+N^i\dd t)(\dd x^j+N^j\dd t),\qquad 0\le t\le1,
\end{equation}
with $\Db^ih_{ij}=0=h^i{}_i$ and $N^i=\Db^i\psi+\beta^i$, $\Db_i\beta^i=0$. Here $\rho_{ij}$ is the metric of the unit $S^3$ , $\Db$ is its covariant derivative, $q=a^2$, and indices on $h$ are moved with $\rho$. Of the ten metric functions, four are removed by diffeomorphisms: the homogeneous time reparametrization by the proper-time gauge $\dot N=0$, which makes the lapse a single number $N_c$; the inhomogeneous one by uniform volume, $\det(\rho\,\ee^h)=\det\rho$, which holds automatically because $\det\ee^h=1$; and the spatial ones by $\Db^ih_{ij}=0$, which removes the scalar and vector parts of the spatial metric. Four more, $\alpha$, $\psi$ and $\beta^i$, have no time derivatives: they are Lagrange multipliers for the Hamiltonian and momentum constraints. The remaining two are the TT polarizations, together with the homogeneous pair $(N,q)$. A homogeneous $\alpha$ is redundant with $N_c$ and is set to zero; the Killing vectors in $\beta$ and the boost combinations of the $l=1$ scalars in $(\alpha,\psi)$ are gauge zero
modes and are excluded from the measure, while the remaining $l=1$ scalar is fixed by the
constraints.

The wave function is defined as
\begin{equation}
\label{eq:Psi}
\begin{split}
\Psi[q_f,h_f]&=\int_{\mathcal C}\dd N_c\int_{\rm NB}^{q_f}\mathcal Dq\int_{h(0)=0}^{h(1)=h_f}\mathcal Dh\int\mathcal D'\alpha\,\mathcal D'\psi\,\mathcal D'\beta\;\Delta_{\rm FP}[N,q,h]\;\ee^{\ii S_{\rm grav}[q,h,\alpha,N^i;N_c]/\hbar},\\
&=\int_{\mathcal C}dN_c\,\exp\Big[-\psi_0(N_c)-\sum_{n\ge2}\frac1{n!}\,\psi_{a_1\cdots a_n}(N_c)h_{f,a_1}\cdots h_{f,a_n}\Big]
\end{split}
\end{equation}
with $S_{\rm grav}$ the Einstein-Hilbert action plus boundary terms, primes denoting the omission of the homogeneous modes, and $\Delta_{\rm FP}$ the Faddeev-Popov determinant of the gauge conditions. In the second line, we have computed the effective action, which depends on the complex lapse $N_c$. The effective action can be decomposed into various wave function coefficients ($\psi_{n}$). Each of them admits the loop expansion following 
\begin{equation}
\label{eq:lp_expansion_wave_function_coefficient}
\begin{split}
&\psi_n=\frac{1}{\hbar}\psi_n^{\rm tree}(N_c)+\psi_n^{\text{1-loop}}(N_c)+\hbar\,\psi_n^{\text{2-loop}}(N_c)+\cdots ,\quad n\geq 2.
\end{split}
\end{equation}
$\psi_0(N_c)$ is independent of the fields and is discussed in detail before in \cite{Ailiga:2024wdx, Mallik:2026iai, Ailiga:2026vlu}. In this work, we will restrict ourselves to the tree-level coefficients, which receive no contribution from the ghosts. It is important to stress that the above definition for the wave function coefficients in eq. (\ref{eq:Psi}) also incorporates the path integral over the background ($q$) rather than holding it fixed. For the contour of integration $\mathcal{C}\in (-\infty,+\infty)$, $\Psi$ satisfies the Wheeler-DeWitt equation.

The aim of this paper is to compute the tree-level coefficients $\psi_2$, $\psi_3$ and $\psi_4$ of the transverse-traceless gravitons defined by~\eqref{eq:Psi}, at a finite final size $q_f$. The background and the lapse are integrated over. Their values at the complex saddles give the physical tree-level coefficients.  We therefore set up the perturbative tree expansion of~\eqref{eq:Psi} at complex lapse. This requires the quartic action, the solution of the second-order constraints on $S^3$, the propagators of the gravitons and of the scale factor on a complex background, and the vertices, organized into a tree expansion valid for every $N_c$. We have chosen the exponential parametrization which preserves the volume in the physical gauge and simplifies the vertex structure.

The path integral over the background requires a set of boundary conditions. We impose the no-boundary (Neumann) condition on the initial slice and a Dirichlet condition on the final slice \cite{DiTucci:2019bui,Ailiga:2026vlu, Krishnan:2016mcj,Ailiga:2024wdx,Mallik:2026iai}. The imaginary initial momentum makes the saddles complex: each consists of a Euclidean cap, which prepares the state at the throat, followed by unitary Lorentzian evolution. On these saddles we derive the optical relations among the wave function coefficients directly from the properties of the no-boundary state, perform the lapse integral with the Picard--Lefschetz method (see \cite{Witten:2010cx} for review), and evaluate all time integrals in closed form at finite size. We study the late-time behaviour of the coefficients and their analytic structure in the angular momenta, and use the large-radius limit as a check against the flat-slicing results of~\cite{Maldacena:2011nz,Bonifacio:2022vwa}. Finally, we compute the cosmological correlators from the Born rule, keeping the sum over both saddles, and analyse when a single saddle suffices.

The findings of the work can be summarized as follows. Here we compute the tree-level graviton coefficients $\psi_2$, $\psi_3$ and $\psi_4$ in closed form at finite size, with the scale factor and lapse integrated over. Three features have no counterpart in earlier work: (i) the cosmological optical theorem holds saddle by saddle without an $\ii\epsilon$, following from antilinearity, hermitian analyticity and south-pole regularity; (ii) integrating over the background produces a homogeneous channel in the trispectrum, required by the Wheeler--DeWitt equation and confirmed against the nonlinear Taub--NUT solution; (iii) the $S^3$ constraint sector and the finite-size coefficients give the exact completion of the flat-slicing graviton bispectrum and trispectrum, including the analytic origin of their poles. For the angular couplings we give general expressions and evaluate them in the homogeneous Bianchi~IX sector; all time integrals are given in closed form.

The paper is organized as follows. In Sec. \ref{sec:setup} we expand the action to quartic order, solve the second-order constraints and describe the background at complex lapse. Sec. \ref{sec:rules} derives the mode functions, propagators and vertices, and organizes the wave function coefficients into a tree expansion. In Sec. \ref{sec:justify} we show how the momentum condition replaces the Bunch--Davies $\ii\epsilon$ and how each saddle factorizes into Euclidean state preparation and Lorentzian evolution. Sec. \ref{antilinearity_compl_rot_cot}  establishes antilinearity and derives the cosmological optical theorem on the complex saddles. Sec.~\ref{sec:lapse_integration} performs the lapse integral, discusses Picard--Lefschetz relevance with a complex Newton constant. In Sec.~\ref{sec:coeffs} we compute tree level coefficients $\psi_2$, $\psi_3$ and $\psi_4$ and discuss the origin of their poles. Sec. \ref{sec:correlator} obtains the correlators by summing over the two saddles and analyze their behaviour. We summarize our findings in Sec.~ \ref{sec:conclusions}.

\textbf{Conventions.} $\Lambda=3H^2$, $\Mp^2=(8\pi G)^{-1}$ and $\kap\equiv V_3\Mp^2/2=\pi/(8G)$, with $V_3=2\pi^2$ the volume of the unit $S^3$. Tensor harmonics on $S^3$ are labelled by $a,b,\dots$.

\section{The Set-up and Action Expansion}
\label{sec:setup}
We start by expanding the Einstein-Hilbert action with the appropriate GHY surface terms up to quartic order in the metric fluctuations. We split the action around the diagonal ansatz $\alpha=N^i=0$ and the non-diagonal piece. It is
\begin{equation}\label{eq:Ssplit}
S_{\rm grav}[q,h;\alpha,N^i;N_c]=S[q,h;0,0;N_c]+ S_c[q,h;\alpha,N^i;N_c]+O(h^5).
\end{equation}
This split, although bookkeeping, turns out to be useful. The non-diagonal part of the action $S_c$ is obtained by solving the second-order constraints in the theory. The Einstein-Hilbert action in the ADM variables takes the following form \cite{Arnowitt:1962hi}
\bea
\label{eq:EHact_ADM}
\mathsf{S}_{\rm grav}[g_\mn]
= \frac{1}{16 \pi G} \int_{\cal M} {\rm d}^4x \sqrt{-g} 
\bigl[
-2 \Lam + {}^{(3)}{\cal R} + K_{ij} K^{ij} - K^2 
\bigr] 
+ \frac{2}{16 \pi G} \int_{\pt {\cal M}} {\rm d} {\bf x} \sqrt{\g} K  \, ,
\eea
where the surface term ensuring well-posed variation. We impose the gauge where the fluctuation is transverse-traceless $\bar{D}^i h_{ij}=h^i_i=0$ and the lapse is constant in the proper time gauge ($\dot{N}=0$, $N_c$ being constant).

We first evaluate the diagonal part of the action in~\eqref{eq:Ssplit} for the metric ansatz in eq. ~\eqref{eq:metric_ansatz} at $\alpha=N^i=0$. Expanding upto quartic terms, we get (see appendix \ref{app:quartic} for derivation)
\begin{align}
S&=\frac{\Mp^2}2\int_{\cal M} {\rm d} t {\rm d} {\bf x} \sqrt{\rho}
\biggl[
(6 -2 \Lam q )N_c - \frac{3\dot{q}^2}{2N_c} 
\biggr]+ \Mp^2\int_{\partial {\cal M}}{\rm d}  {\bf x} \sqrt{\rho}\frac{3q\dot{q}}{2N_c}\biggl|^0_1\notag\\
&+\frac{\Mp^2}2\int_{\cal M}\dd t\,\dd^3x\sqrt\rho\,\Big\{\frac{q^2}{4N_c}\dot h_{ij}\dot h^{ij}+\frac {N_c}{4}\,h^{ij}\Db^2h_{ij}-\frac {N_c}{2}\,h_{ij}h^{ij}\notag\\
&\qquad+N_c\Big[\tfrac14h^{ij}\Db_jh^{km}\big(\Db_ih_{km}-2\Db_mh_{ik}\big)-\tfrac13\Tr h^3\Big]\notag\\
&\qquad-\frac{q^2}{48N_c}\Tr[h,\dot h]^2+N_c P_4+\frac {N_c}{24}\big(h_{ij}h^{ij}\big)^2\Big\}+\mathcal{O}(h^5)+S_{\rm bd} ,\notag\\
&\equiv S_0+S_2+S_3+S_4+\mathcal{O}(h^5).
\label{eq:Squartic}
\end{align}
where $S_n$ is $\mathcal{O}(h^n)$.  $S_3$ and $S_4$ define the interaction vertices. $S_{\rm bd}$ is any additional surface terms. In the above action, we have imposed gauge condition. The quartic two-derivative spatial vertex is
\begin{equation}
\label{eq:P4}
\begin{split}
&P_{4}=\tfrac18X_1-\tfrac18X_2-\tfrac1{12}X_3+\tfrac1{24}X_4+\tfrac16X_5+\tfrac1{24}X_6-\tfrac1{24}X_7,\\
\text{where,} \quad & X_1=h_{ij}h_{km}\Db_jh_{mn}\Db_kh_{in}, \quad X_2=h_{ij}h_{ik}\Db_jh_{mn}\Db_kh_{mn},\\X_3&=h_{ij}h_{km}\Db_mh_{jn}\Db_nh_{ik}\quad
X_4=h_{ij}h_{km}\Db_nh_{jm}\Db_nh_{ik}\\X_5&=h_{ij}h_{ik}\Db_kh_{mn}\Db_nh_{jm},\quad X_6=h_{ij}h_{ik}\Db_mh_{kn}\Db_nh_{jm},\\
X_7&=h_{ij}h_{ik}\Db_nh_{km}\Db_nh_{jm}.
\end{split}
\end{equation}
It is important to stress that owing to the exponential parametrization the vertex structure gets simplified: it has no pure tensor vertex due to the cosmological constant ($\Lambda$) and no cubic time derivative vertex. Quartic interaction has both the spatial and kinetic vertex. Spatial interaction terms are independent of the background and it appears only through the kinetic vertex.


\subsection{Second-order constraints}
\label{sec:constraints}
We now solve the local Hamiltonian and momentum constraints for the second-order lapse and shift and compute $S_c$ in eq. ~\eqref{eq:Ssplit}. The Hamiltonian and momentum constraints are linear in $\alpha$ and $N^i$, with sources built from $h$. At linear order the sources are $R^{(1)}[h]$ and $\Db^ih_{ij}$-type terms, which vanish for TT $h$ on the round $S^3$. There is no first-order constraint, so $\alpha,\hat N^i=O(h^2)$. and $\hat\gamma=\rho\,\ee^h$. As a result, in the action only the terms quadratic in $(\alpha,\hat N)$ with background coefficients and the terms linear in $(\alpha,\hat N)$ and quadratic in $h_{ij}$ are needed. Anything else, such as $\alpha^2h^2$ or $\alpha\hat Nh$, is $\mathcal{O}(h^5)$ or higher. This is why the constraint sector starts contributing at the quartic order in the wave function coefficient. The homogeneous ($l=0$) sector is the lapse $N_c$ and the scale factor $q$, which are already present separately in \cref{eq:Psi}. The fields $\alpha$ and $\hat N^i=\Db^i\hat\psi+\hat\beta^i$ are those of~\eqref{eq:metric_ansatz}. The part of the action quadratic in $(\alpha,\hat\psi,\hat\beta)$, plus its sources, is then (see appendix \ref{app:quartic} for derivation)
\begin{equation}\label{eq:Lc}
\begin{split}
 S_c=\frac{\Mp^2}2\int_0^1\!\dd t\!\int\!\dd^3x\sqrt\rho\,\Big[&-\frac{3\dot{\qb}^2}{2N_c}\,\alpha^2-2\dot{\qb}\,\alpha\,\Db^2\hat\psi\\
&+N_c\Big(2\hat\psi\,\Db^2\hat\psi-\tfrac12\hat\beta^i(\Db^2+2)\hat\beta_i+\alpha\,\hat\jmath_\alpha+\hat N^i\hat\jmath_i\Big)\Big],
\end{split}
\end{equation}
where we define the rescaled shift $\hat N^i=(\qb/N_c)N^i$ (hence $\hat\psi$, $\hat\beta$). The sources are
\begin{align}
\hat\jmath_\alpha&=\hat R^{(2)}-\frac{\qb^2}{4N_c^2}\Tr\dot h^2=-\frac14\Big(\Db_kh_{ij}\Db_kh_{ij}+\frac{\qb^2}{N_c^2}\,\dot h_{ij}\dot h_{ij}\Big)-\frac12h_{ij}h_{ij},\label{eq:jalpha}\\
\hat\jmath_l&=-\frac{\qb}{2N_c}\Big(\Db_i[h,\dot h]_{il}+\dot h_{ik}\Db_lh_{ik}\Big).\label{eq:jl}
\end{align}
The lapse enters the sources exactly as it enters the graviton action: time derivatives come with $\qb/N_c$, gradients and the curvature term with no power of $N_c$. The overall factor $N_c$ in~\eqref{eq:Lc} then produces the familiar pattern $\qb^2\dot h^2/N_c$ versus $N_c(\Db h)^2$.
The Euler--Lagrange equations are the second-order constraints. In terms of
\begin{equation}\label{eq:Zdef}
J\equiv\hat\jmath_\alpha,\qquad Y\equiv\Db^i\hat\jmath_i,\qquad \mathcal Z\equiv2N_cJ-\dot{\qb}\,Y ,
\end{equation}
their solution is
\begin{gather}\label{eq:alpha2}
\alpha^{(2)}=\frac{N_c}{2\dot{\qb}^2}\,(\Db^2+3)^{-1}\mathcal Z,\qquad
\Db^2\hat\psi^{(2)}=\frac{N_c}{2\dot{\qb}}\,J-\frac{3\dot{\qb}}{2N_c}\,\alpha^{(2)},\\
\hat\beta^{(2)}=(\Db^2+2)^{-1}\hat\jmath^{\,T}.\notag
\end{gather}
Here $\hat\jmath^{\,T}_i=\hat\jmath_i-\Db_i\Db^{-2}Y$ is the transverse part.

Since $S_c$ is quadratic in $(\alpha,\hat\psi,\hat\beta)$, its on-shell value is half the source terms. We insert~\eqref{eq:alpha2}, use $\Db^{-2}(\Db^2+3)^{-1}=\tfrac13[\Db^{-2}-(\Db^2+3)^{-1}]$, and complete the square:
\begin{equation}
\label{eq:dS4sq}
\begin{split}
S_c=\frac{\Mp^2}2\int_0^1\!\dd t\,N_c\!\int\!\dd^3x\sqrt\rho\,\Big[&
\frac{1}{8\dot{\qb}^2}\,\mathcal Z\,(\Db^2+3)^{-1}\mathcal Z
-\frac18\,Y\,\Db^{-2}Y\\
&+\frac12\,\hat\jmath^{\,T}\!\cdot(\Db^2+2)^{-1}\hat\jmath^{\,T}\Big].
\end{split}
\end{equation}
$\bar D^{-2}$ acts on functions except constants, and $(\bar D^2+3)^{-1}$ and
$(\bar D^2+2)^{-1}$ act on the complement of their $l=1$ kernels. Eqs. (\ref{eq:alpha2}) are solvable only if the $l=1$ projections of the sources,
$P_{l=1}Z$ and $P_{l=1}\hat\jmath^{\,T}$, vanish. These are the linearization-stability
charges \cite{Moncrief:1975} of the de Sitter isometries; we show in Appendix \ref{app:quartic} that they vanish
identically at the no-boundary saddles. So the six Killing shifts and the four boost directions are residual gauge
zero modes and are excluded from the measure in eq.~(2). The orthogonal $l=1$ scalar
combination is not a zero mode: it is fixed by the constraints, is included in eq. (13),
and contributes only for adjacent levels, $|l_a-l_b|=1$ (Appendix~\ref{app:quartic}). 


\subsection{The background at complex lapse}
\label{sec:background}
To determine the evolution, one needs to impose certain conditions at the two boundaries. We impose the following boundary condition for the background 
\begin{equation}
\label{eq:neuman_condition}
\begin{split}
&\pi_q:=-\frac{3\dot{q}(0)}{2N_c}=-3i,\qquad \text{and}\qquad q(1)=q_f
\end{split}
\end{equation}
The momentum condition implies the regularity at the south pole and selects the Hartle-Hawking vacuum. It is straightforward to generalize the initial condition to the one parameter ($\beta$) family of robin condition $\pi_q+\beta q=-3i$, see \cite{Ailiga:2023wzl, Ailiga:2025resolving,Ailiga:2024wdx}. To find the classical geometries, we vary the background action w.r.to $q$, yielding $\ddot q=2H^2N^2$. The on-shell equation is

\begin{equation}
\label{eq:qbar}
\begin{split}
H^2\qb(t)=s(t)^2+\nu^2,\qquad \nu(N_c)^2\equiv H^2q_f-s(1)^2,\qquad s(t)\equiv H^2N_ct+\ii
\end{split}
\end{equation}
For future purposes, we define $x_f=\sqrt{H^2q_f-1}=\tan \vt$. Adding the boundary term required by the Neumann condition at $t=0$, we get
\begin{equation}
\label{eq:S0def}
S_0(N_c)=2\kap\int_0^1\!\dd t\Big[-\frac{3\dot{\qb}^2}{4N_c}+3N_c\big(1-H^2\qb\big)\Big]-\frac{3\kap}{N_c}\,\qb(0)\dot{\qb}(0).
\end{equation}
The no-boundary saddles described are complex and given by 
\begin{gather}
\label{eq:saddles}
N_\pm=\frac{-\ii\pm x_f}{H^2},\qquad \qb(t)=2\ii Nt+H^2N^2t^2.
\end{gather}
Evaluating~\eqref{eq:S0def} on~\eqref{eq:saddles} gives the closed form
\begin{equation}
\label{eq:S0}
S_0(N_c)=\kappa\big[\,2H^4N_c^3+6\ii H^2N_c^2-6H^2q_fN_c-6\ii q_f\,\big],\qquad
\frac{\ii}{\hbar}S_0(N_\pm)=\frac{4\kappa}{\hbar H^2}\big(1\mp \ii x_f^3\big).
\end{equation}
At the saddles $\nu^2=1$, i.e.\ $s_1=\pm x_f$.
For $H^2q_f>1$, the saddles are complex, while for $H^2q_f<1$, the saddles are Euclidean.
The modulus of the saddle weight is the Hartle-Hawking factor $\ee^{4\kap/\hbar H^2}=\ee^{\pi/2G\hbar H^2}$.

We define the conformal angle $\chi$ and its exponential as
\begin{gather}\label{eq:chi}
\tan\chi=\frac{s}{\nu},\qquad \dd\eta=\frac{\dd\chi}{\nu},\qquad \X\equiv\ee^{\ii\chi}.\notag
\end{gather}
In the above coordinate the background metric at the saddles becomes global de-sitter space $ds^2=(-d\eta^2+d\Omega_3^2)/H^2\cos^2\eta$, where $\eta\in[-\pi/2,\pi/2]$.
The branch points of $\nu$ are at $s_1=\pm H\sqrt{q_f}$. We take the branch with $\Re\nu>0$ near the saddles, so that $\nu(N_\pm)=1$. The initial point is $\chi_0=\ii\,\mathrm{artanh}(1/\nu)$.

\begin{figure}[t]
\centering\includegraphics[width=0.92\textwidth]{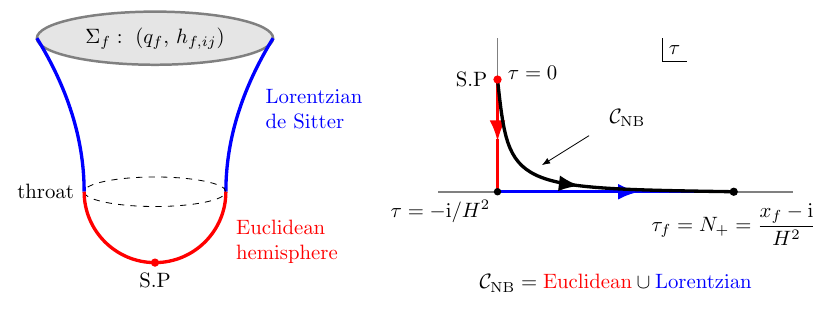}
\caption{Left: the no-boundary saddle. The Euclidean hemisphere attached to the Lorentzian de Sitter at the throat. Right: the same decomposition in the complex lapse time $\tau=N_c t,\,\, t\in[0,1]$; the throat is at $t_*=1/(1+\ii x_f)$. The curved complex contour ($\mathcal{C}_{\rm NB}$) is homotopic to the vertical-plus-horizontal segment.}
\label{fig:contour}
\end{figure}

At $N_+$, the saddle geometry can be summarized as
\begin{center}
\renewcommand{\arraystretch}{1.35}
\begin{tabular}{l|ccc}
 & $t$ & $\eta$ & $q(t)$\\\hline
south pole & $0$  & $\ii\infty$ & $0$\\
throat & $t_*=(1+\ii x_f)^{-1}$ & $0$ &  $1/H^2$\\
final slice & $1$  & $\vt$ & $q_f$\\
future infinity & -- &   $\pi/2$ & $\infty$
\end{tabular}
\end{center}
At $N_-$ the same holds with $\eta\to-\bar\eta$, so the final slice is at $\eta=-\vt$. The final size is the boundary datum, $a_f=\sqrt{q_f}=1/(H\cos\vt)$. We write
\begin{equation}
\delta\equiv\tfrac\pi2-\vt,\qquad a_f=\frac1{H\sin\delta},
\end{equation}
so that late times are $\delta\to0$, i.e.\ $H^2q_f\to\infty$. The no-boundary contour
\begin{equation}\label{eq:CNB}
\CNB:\quad \ii\infty\ \xrightarrow{\ \eta=\ii y\ }\ 0\ \xrightarrow{\ \eta\in\mathbb R\ }\ \vt
\end{equation}
is, in lapse time, the broken path $t:0\to t_*\to1$. On the first segment $N_+t$ is imaginary (Euclidean hemisphere); on the second $N_+\dd t$ is real (global de~Sitter). The straight segment $t\in[0,1]$ is homotopic to it, see fig. \ref{fig:contour}.

\section{Tree expansion at complex lapse}
\label{sec:rules}

\subsection{On-shell}
\label{sec:modes}
We start by considering the free theory of the quadratic fluctuation. 
We expand the tensors in real orthonormal TT harmonics on the unit $S^3$ \cite{Higuchi:1986wu},
\begin{equation}
\label{eq:harmonics}
h_{ij}(t,x)=\sum_ah_a(t)\,G^a_{ij}(x),\qquad
-\Db^2G^a_{ij}=(\lambda_a-2)\,G^a_{ij},\qquad
\int\!\dd^3x\sqrt\rho\;G^a_{ij}G^{b\,ij}=\delta^{ab}.
\end{equation}
Here $\lambda_a=l_a(l_a+2)=n_a^2-1$ with $l_a\ge2$, and level $l$ carries $g_l=2(l-1)(l+3)$ states (both helicities). The quadratic term yields
\begin{equation}
\label{eq:S2modes}
S_2=\frac{\Mp^2}8\sum_a\int_0^1\!\dd t\,\Big[\frac{\qb^2}{N_c}\,\dot h_a^2-N_c\lambda_a\,h_a^2\Big].
\end{equation}
The label $n=l+1$ is natural because the eigenvalues of the Laplacian are even in $n$. The fluctuation problem knows $n$ only through $n^2$, and the reflection $n\to-n$, which exchanges the two independent solutions below, is the one used in the optical theorem (\ref{antilinearity_compl_rot_cot}). The equation of motion for ~\eqref{eq:S2modes} is
\begin{equation}\label{eq:modeeq}
\mathcal O_ah_a=0,\qquad \mathcal O_a\equiv-\frac{\dd}{\dd t}\Big(\frac{\qb^2}{N_c}\frac{\dd}{\dd t}\Big)-N_c\lambda_a .
\end{equation}
Two independent solutions of~\eqref{eq:modeeq} are
\begin{equation}
\label{eq:fg}
\begin{split}
&f_\xi(t)=\tfrac12\,\X^{\xi-1}A_\xi(\X^2),\qquad
g_\xi(t)\equiv-f_{-\xi}(t)=\tfrac12\,\X^{-\xi-1}B_\xi(\X^2), \\
\text{where,}\qquad& A_\xi(z)=(\xi+1)+(\xi-1)z,\quad B_\xi(z)=(\xi-1)+(\xi+1)z\\
&\quad\xi(N_c)=\frac{\sqrt{\nu(N_c)^2+\lambda}}{\nu(N_c)},
\end{split}
\end{equation}
The branch of $w^{\xi/2}$ is fixed by continuity along $t\in[0,1]$. At a saddle $N_\pm$, $\xi_a=n_a$, and in terms of $w$, $f_n=\tfrac12w^{l/2}(l+2+l\,w)\equiv F_l(w)$. On the two segments, Lorentzian and Euclidean, respectively, it is
\begin{equation}\label{eq:fsegments}
f_n(\ii y)=\cosh y\,(n+\tanh y)\,\ee^{-ny},\qquad f_n(\eta)=\ee^{\ii n\eta}(n\cos\eta-\ii\sin\eta)\quad(\eta\in\mathbb R).
\end{equation}
The first is regular on the cap (decaying for $y>0$), and the second is the Euclidean-vacuum mode of global de Sitter \cite{Higuchi:2002sc}. The tensor equation is solved with Dirichlet $h(1)=h_f$ together with the no-boundary condition $h_{ij}(t=0)=0$ at the south pole. 


\subsection{Propagators} 
\label{sec:K}
In this section, we compute the graviton propagators at the complex saddles. There are two types of propagators: one is the bulk-to-boundary propagator, which connects a point on the final hypersurface ($\Sigma_f$, with size $q_f$) to a bulk point, and the other is a bulk-to-bulk propagator, connecting two bulk points. The bulk points could be either in the Lorentzian or on the Euclidean cap.


\paragraph{Bulk-to-boundary propagator:}

It vanishes at $\chi_0$ and equals one at $\vt$ is
\begin{equation}
\label{eq:K}
K_a(t;N_c)=\frac{L_a(\chi)}{L_a(\vt)},\qquad L_a\equiv f_{\xi_a}+\rho_a\,f_{-\xi_a},\qquad
\rho_a(N_c)=\Big(\frac{\nu-1}{\nu+1}\Big)^{\xi_a}\frac{\nu\xi_a+1}{\nu\xi_a-1}.
\end{equation}
The branch of the power is fixed by continuity along the image of $t\in[0,1]$. Since $\rho\propto(\nu-1)^{\xi}$, the second solution decouples \emph{non-analytically} at the saddles, $\rho=O((N-N_\pm)^{l+1})$. At $N_\pm$ only the regular solution survives. On the $N_+$ saddle, we get
\begin{equation}
\label{eq:KHH}
K_n(t)=\frac{f_n(t)}{f_n(1)}
=t^{\frac{l}{2}}\left[\frac{1-ix_f}{2-(1+ix_f)\,t}\right]^{\frac{l+2}{2}}
\frac{n+1-(1+ix_f)\,t}{n-ix_f}.
\end{equation}
Equivalently, in global conformal time ($\eta$),
$K_n=\frac{\cos\eta}{\cos\vartheta_f}\frac{n-i\tan\eta}{n-i\tan\vartheta_f}\,e^{in(\eta-\vartheta_f)}$. On $N_-$ replace $x_f\to-x_f$.

\paragraph{Bulk-to-bulk propagator:}
We define the bulk-to-bulk propagator as $G_a(t,t'; N_c)$ for complex background $N_c$ with the initial regularity condition and $G_a(t,1)=0$ is
\begin{equation}
\label{eq:G}
\mathcal O_aG_a=\delta(t-t'),\qquad G_a(t,t';N_c)=\frac{H^2\,L_a(\chi_<)\,R_a(\chi_>)}{2\ii\nu^3\xi_a(\xi_a^2-1)\,L_a(\vt)},
\end{equation}
with $R_a(\chi)=f_{\xi}(\vt)\,g_\xi(\chi)-g_\xi(\vt)\,f_\xi(\chi)$, and $<$, $>$ referring to the ordering along the contour. The two-point function for the free graviton is 
\begin{equation}
\label{eq:propgator}
\langle h_a(t)h_b(t')\rangle_0=\ii\hbar\,(4/\Mp^2)\,\delta_{ab}\,G_a(t,t';N_c).
\end{equation}
At the $N_+$ saddle, the bulk-to-bulk propagator evaluates to, (with $K_{\pm n}(t)=f_{\pm n}(t)/f_{\pm n}(1)$)
\begin{equation}
\label{eq:GHH}
G_n(t,t')=c_n\Big[K_n(t)K_n(t')-K_n(t_<)\,K_{-n}(t_>)\Big],\qquad
c_n=\frac{\ii H^2|f_n(1)|^2}{2n\lambda_n}.
\end{equation}
On the Euclidean cap $f_{\pm n}$ is real, so the time ordering part of $G_n$ is purely imaginary. However, on the Lorentzian segment
$K_{-n}(t)=K_n(t)^*$, so that
$G_n=c_n\big[K_n(t)K_n(t')-K_n(t_<)K_n^*(t_>)\big]$: the Bunch--Davies structure
of ~\cite{Bonifacio:2022vwa, Goodhew:2021oqg}, a Feynman part minus a boundary image
term enforcing the Dirichlet condition. One can also consider the mixed case where one of the point is on the cap and the other is on the Lorentzian segment.

\subsection{Vertices and the tree expansion}
\label{sec:tree_expansion}

To compute the vertices and organize the tree-level wave function coefficients in a systematic manner, we write the classical fluctuation solution of the interacting theory as
\begin{equation}
\label{eq:formal_solution}
\begin{split}
&q^{\rm cl}(t)=\qb(t;N_c)+\int_0^1\!\dd t'\,G_Q(t,t')\,J_Q(t')\Big|_{h^{\rm cl}}\\
&h^{\rm cl}_a(t)=K_a(t;N_c)\,h_{f,a}-\frac4{\Mp^2}\int_0^1\!\dd t'\,G_a(t,t')\,J_a(t')\Big|_{h^{\rm cl}}, 
\end{split}
\end{equation}
where $\bar{q}$ is the classical on-shell solution, $Q$ is the fluctuation of the background, $G_Q(t,t')=N_c\big(1-\max(t,t')\big)/3\kappa$ is the bulk to bulk propagator for background and $J_Q=\delta S_{2}/\delta q$, see appendix \ref{sec:q_propagator}. $h_a(1)=h_{f,a}$ and $J_a=\delta S_{\rm int}/\delta h_a$. $S_{\rm int}$ is the interaction cubic and quartic order action ($S_3$ and $S_4$). Substituting the above ansatz for the on-shell action together with second-order constraints, we obtain the following tree-level expansion of the action

\begin{align}
&S_{\rm grav}\big[q_{\rm cl},h_{\rm cl},\alpha_{\rm cl},N^i_{\rm cl};N_c\big]\notag\\={}&S_0(N_c)+\frac{\Mp^2}8\sum_a\frac{\qb_f^2}{N_c}\dot K_a(1)\,h_{a}^2
+\frac{\Mp^2}{2}\,\frac1{3!}\sum C_{abc}\,I_{abc}\,h_ah_bh_c\notag\\
&+\frac{\Mp^2}{2}\,\frac1{4!}\sum\Big[D_{abcd}\,I_{abcd}+\sum_{(ab|cd)}V^K_{ab|cd}\,I^{\rm kin}_{ab|cd}+V^{\rm con}_{abcd}\Big]h_ah_bh_ch_d\notag\\
&-\frac{2}{\Mp^2}\iint J_e\,G_e\,J_e\Big|_{J_e=\frac{\Mp^2}{4}\sum C_{ebc}N_cK_bK_ch_bh_c}\notag\\
&+\frac12\iint J_Q\,G_Q\,J_Q\Big|_{J_Q=\frac{\Mp^2}{4N_c}\qb\sum_a\dot K_a^2h_a^2}+O(h^5).
\label{eq:Siter}
\end{align}
with the following time integrals
\begin{equation}
\label{eq:timeints}
I_{a_1\cdots a_m}=\int_0^1\!N_c\dd t\prod_{r=1}^mK_{a_r},\qquad I^{\rm kin}_{ab|cd}=\int_0^1\!\dd t\,\frac{\qb^2}{N_c}\dot K_a\dot K_bK_cK_d .
\end{equation}
In the second line, the first two terms are the background and the free graviton contribution (surface term), while the third term is the cubic-order contact interaction term. The third and fourth lines correspond to the quartic-order interaction term. There are two kinds of terms: contact and exchange terms. Contact vertices receive contributions from three components: spatial vertices ($D_{abcd}$), kinetic vertices ($V^K_{ab|cd}$), and constraint vertices arising from $V^{\rm con}_{abcd}$. Here $(ab|cd)$ denotes a splitting of the four legs into two pairs: the legs to the left of the bar carry the time derivatives, and those to the right do not.
The sum runs over the $\binom42=6$ choices of the differentiated pair $(ab|cd),\ (ac|bd),\ (ad|bc),\ (bc|ad),\ (bd|ac),\ (cd|ab).$ The coupling $V^K_{ab|cd}$ of~\eqref{eq:couplings} is symmetric within each pair and under the exchange of the two pairs, $V^K_{ab|cd}=V^K_{cd|ab}$. The contribution from the constraint sector can be decomposed into a vertex part ($E^X_{\sigma(abcd)}$) and the time-integral part ($I^{[X]}_{\sigma(abcd)}$) 
\begin{equation}
\label{eq:Vcon-factorised}
\begin{split}
V^{\rm con}_{abcd}=\sum_{\sigma\in S_4} \Big[\;&E^{\alpha\alpha}_{ab|cd}\,I^{[0]}_{abcd}+E^{\alpha\dot\alpha}_{ab|cd}\,I^{[2]}_{ab|cd}+E^{\dot\alpha\dot\alpha}_{ab|cd}\,I^{[4]}_{abcd}\\
&+E^{\alpha\psi}_{ab|cd}\,I^{[1]}_{abc|d}+E^{\dot\alpha\psi}_{ab|cd}\,I^{[3]}_{ab|cd}+\big(\tfrac38E^{\psi\psi}_{ab|cd}-\tfrac12E^{\beta\beta}_{ab|cd}\big)\,\tilde I^{[2]}_{ab|cd}\Big],
\end{split}
\end{equation}
where $S_4$ is the permutation group of order $4$, which makes the sum fully symmetric. The constraint-induced part is a $V^{\rm con}_{abcd}$ of angular couplings times single time integrals. The six time integrals can be written compactly as (see table \ref{tab:convertices}; also see Appendix \ref{app:conintegrals})

\begin{equation}
\label{eq:Ieff_main}
\begin{aligned}
&I^{[X]}=\int_0^1 dt \,w_X(t) \prod_{r\in D_X}\dot{K}_r \prod_{r\notin D_X}K_r,\\
\text{where}\quad& \{D_0,D_1,D_2,D_{\bar{2}},D_3,D_4\}=\{\phi,d,(c,d),(b,d),(a,b,d),(a,b,c,d)\}.
\end{aligned}
\end{equation}
\begin{table}[t]
\centering\footnotesize
\renewcommand{\arraystretch}{1.45}
\begin{minipage}[t]{0.53\linewidth}
\centering
\textbf{(a)} Feynman rules\\[3pt]
\begin{tabular}{@{}l|l@{}}
\hline
element & rule\\
\hline
external leg $a$ & $K_a(t;N_c)$, eq.~\eqref{eq:K}\\
internal TT line $e$ & $-\frac4{\Mp^2}\,G_e(t,t';N_c)$, eq.~\eqref{eq:G}\\
cubic vertex & $\frac{\Mp^2}2\,C_{abc}\int_0^1\!N_c\,\dd t$\\
quartic vertex (spatial) & $\frac{\Mp^2}2\,D_{abcd}\int_0^1\!N_c\,\dd t$\\
quartic vertex (kinetic) & $\frac{\Mp^2}2\,V^K_{ab|cd}\int_0^1\!\dd t\,\frac{\qb^2}{N_c}$, $\partial_t$ on $a,b$\\
constraint vertices& $\frac{\Mp^2}{2}\,\mathcal E^X_{ab|cd}\int_0^1\!\dd t\,w_X(t)$, see (b)\\
\hline
\end{tabular}
\end{minipage}\hfill
\begin{minipage}[t]{0.45\linewidth}
\centering
\textbf{(b)} constraint vertices\\[3pt]
\begin{tabular}{@{}c|c|c|c@{}}
\hline
$X$ & $\mathcal E^X_{ab|cd}$ & $w_X(t)$ & $\partial_t$ on\\
\hline
$0$ & $E^{\alpha\alpha}$ & $\frac{N_c^3}{2\dot{\qb}^{2}}$ & none\\
$1$ & $E^{\alpha\psi}$ & $-\frac{N_c\qb}{2\dot{\qb}}$ & $d$\\
$2$ & $E^{\alpha\dot\alpha}$ & $\frac{N_c\qb^{2}}{\dot{\qb}^{2}}$ & $c,d$\\
$\tilde2$ & $\frac38E^{\psi\psi}-\frac12E^{\beta\beta}$ & $\frac{\qb^{2}}{N_c}$ & $b,d$\\
$3$ & $E^{\dot\alpha\psi}$ & $-\frac{\qb^{3}}{2N_c\dot{\qb}}$ & $a,b,d$\\
$4$ & $E^{\dot\alpha\dot\alpha}$ & $\frac{\qb^{4}}{2N_c\dot{\qb}^{2}}$ & $a,b,c,d$\\
\hline
\end{tabular}
\end{minipage}
\caption{Tree-level Feynman rules for $\Gamma_n(N_c)$ at fixed complex lapse, with $\psi_n=-\frac\ii\hbar\Gamma_n$. (a) External legs carry labelled harmonics, so there are no symmetry factors. (b) The six constraint-induced quartic vertices, each $\frac{\Mp^2}{2}\mathcal E^X_{ab|cd}\int_0^1\dd t\,w_X$ with time derivatives on the listed legs; attaching $K_r$ or $\dot K_r$ gives the integrals $I^{[X]}$ of eq.~\eqref{eq:Ieff}, and the vertex is summed over the $24$ permutations of the labels.}
\label{tab:rules}
\label{tab:convertices}
\end{table}
In the fourth line in eq. (\ref{eq:Siter}), we have the contribution from the exchange diagram. It receives the contribution from the bulk-to-bulk propagator. The summation over the exchange vertices yields three channels: $s, t, u$. All the integrals so far involve only fixed background ($\bar{q}$); the fluctuation of the homogeneous background is encoded in the final line in eq. \ref{eq:Siter}. Holding the background fixed would eliminate this term; integrating over $q$, it survives at the saddle and contributes at the quartic order.

Thus, we have separated the wave function coefficients ($\psi_n$) into various diagrams, and each diagram has a tensor structure defined on the unit sphere $S^3$, multiplied by the time integrals. In what follows, we focus on these time integrals at the complex saddles. The angular vertices, which are real, coupling, and independent of time, are discussed in Appendix \ref{sec:vertices_appendic}. 
In general, $\psi_n$ is the sum of connected tree graphs built from the elements of \cref{tab:rules}. Equivalently, in the form natural for $\ee^{\ii S/\hbar}$, each vertex carries $(\ii/\hbar)\times$coupling and each internal line $\ii\hbar\cdot(4/\Mp^2)G$. A tree with $V$ vertices has $V-1$ internal lines, so the factors $(\ii/\hbar)^V(\ii\hbar)^{V-1}$ leave exactly one $1/\hbar$. 

\section{Comparison with real de-sitter and $i\ep$}
\label{sec:justify}

In the standard treatment, the background is a real Lorentzian de Sitter space and the coefficients are often computed in the flat slicing. The vacuum is selected by an $\ii\epsilon$ at past infinity, $\eta_*\to-\infty(1-\ii\epsilon)$, which damps the negative-frequency solution \cite{Maldacena:2002vr, Bonifacio:2022vwa}. Here, $\eta_*$ is the conformal time in flat slicing. In our lapse formulation, the choice of vacuum isn't imposed by hand. It is the output of the path integral, where a suitable initial boundary condition is imposed. The only initial datum is the momentum condition $\dot{\qb}(0)/2N_c=\ii$. It is imaginary, so the saddles $N_\pm$ of \eqref{eq:saddles} are complex, and the contour $t\in[0,1]$ starts at the south pole of a Euclidean cap and asymptotes to the Lorentzian de-Sitter (\cref{fig:contour}). Hence, the saddle geometry is complex and also dominates the path integral. The same no-boundary condition also fixes the fluctuation condition to be $h_{ij}=0$. The mode functions in eq. \eqref{eq:modeeq} have a regular singular point at the south pole, with Frobenius exponents $(-1\pm n)/2$. Finiteness of the action keeps only the regular solution $f_n=\tfrac12w^{l/2}A_n(w)$ for $n>0$, while for $n<0$ the other solution becomes regular. No data are imposed on the cap: this is the precise sense of ``no boundary'', and it plays the role of the $\ii\epsilon,\ep>0$ in the conventional approach. The sign of $\ep$ is fixed by the corresponding sign in the momentum condition. The Hartle-Hawking vacuum corresponds to the positive imaginary momentum as chosen in eq. (\ref{eq:neuman_condition}). 

Imposing appropriate constraints, the wave function can be written schematically in the following operator form
\begin{equation}
\label{eq:wave_function_operator_form}
\Psi(q_f,h_f)=\int_{\mathcal C}\!\dd N_c\;\langle q_f,h_f|\,\ee^{-\ii N_c\hat{\mathcal H}/\hbar}\,|{\rm NB}\rangle .
\end{equation}
where the no-boundary state is defined as $|\rm NB\rangle=|\pi_q=-3i\rangle\otimes |h_{ij}=0\rangle$.
Over the whole real line $\mathcal{C}\in (-\infty,+\infty)$, this is the projector $\delta(\hat{\mathcal H})$, so $\hat{\mathcal H}\Psi=0$, which is the Wheeler-DeWitt equation; also see appendix \ref{app:WDW}. The quantity $\langle q_f,h_f|\,\ee^{-\ii N_c\hat{\mathcal H}/\hbar}\,|{\rm NB}\rangle$ is defined as path integral over $q(t)$ and $h_{ij}$ as defined in eq. (\ref{eq:Psi}). Defining the operator $U(N_c)$ as
\begin{equation}
\label{eq:operator}
U(N_c)=\ee^{-\ii N_c\hat{\mathcal H}/\hbar},\qquad U(N_c)^\dagger=U(-N_c^*).
\end{equation}
The above operator generalizes the evolution operator to complex geometry ($N_c$). Evaluating it at the no-boundary saddle ($N_+$), we obtain
\begin{equation}
\label{eq:evo_oper_complex_sadd}
U(N_+)=\ee^{-\ii N_+\hat{\mathcal H}/\hbar}=\underbrace{\ee^{-\ii(x_f/H^2)\hat{\mathcal H}/\hbar}}_{\text{Lorentzian unitary for real $x_f$}}\times\,\,\underbrace{\ee^{-\hat{\mathcal H}/(H^2\hbar)}}_{\text{euclidean cap}}.
\end{equation}
The first part on the right-hand side defines the usual unitary evolution for real $x_f$; i.e., in the Lorentzian regime  ($q_f>1/H^2$). The part multiplying it is the contribution from the Euclidean cap that prepares the state at the throat ($q_f<1/H^2$) and does not carry any unitary evolution. For the saddle $N_-$, the Lorentzian evolution has the opposite sign (plus instead of minus), while the Euclidean cap remains the same. One can schematically write the integrand in eq. \ref{eq:wave_function_operator_form} as
\begin{equation}
\label{eq:nb_and_cap_state}
\begin{split}
\langle q_f, h_f|U(N_+)|{\rm NB}\rangle&=\langle q_f, h_f|e^{-i x_f\hat{H}/\hbar H^2}\times e^{-\hat{H}/H^2\hbar}|{\rm NB}\rangle\\
&=\langle q_f, h_f|e^{-i x_f\hat{H}/\hbar H^2}|{\rm CAP}\rangle \quad\Rightarrow \quad\text{Unitary evolution}
\end{split}
\end{equation}
In the above equation, $|{\rm CAP}\rangle $ is the state at the throat, prepared by the no-boundary state $|{\rm NB}\rangle $ at the south pole of the hemisphere. Hence, when dealing with complex saddles, we include the Euclidean preparation along with the Lorentzian evolution in the description. This contrasts with the scenario where a different $i\ep$ prescription is taken together with the Lorentzian de-Sitter; see also \cite{Goodhew:2024eup, Albayrak:2023hie,Baumgart:2020oby}, where a similar unitarity problem arises when $i\ep$ is taken in the definition of the contour. From the saddles in eq. (\ref{eq:saddles}), we get $N_+=-N_-^*$. This is the antilinearity property of the theory $\mathcal{R}:N_c\rightarrow -N_c^*$; see \cite{Ailiga:2025resolving,Lehners:2023yrj,Goodhew:2024eup}, see table \ref{tab:comparison} for the comparison. This relates the Feynman rules and the propagators of one saddle to the other. 
\begin{table}[h]
\centering
\begin{tabular}{|l|l|}
\hline
Lorentzian time ($T$) & Complex saddle ($N_\sigma$)\\
\hline
$U(T)^\dagger=U(-T)$  & $U(N_c)^\dagger=U(-N_c^*)$ \\
(unitarity)& antilinearity: $\mathcal{R}:N_c\rightarrow -N_c^*$\\
\hline
Hermitian analyticity $K^*_{-k^*}=K_k$ & $[K_{-n}(\bar\chi)]^*=K_n(\chi)$ \\
\hline
Bunch--Davies $i\epsilon$, $\epsilon>0$ & $\dot{\bar q}(0)/2N_c=i$ (south-pole regularity)\\
\hline
\end{tabular}
\caption{The complex Hartle--Hawking saddle compared with Lorentzian de Sitter.}
\label{tab:comparison}
\end{table}

Another difference arises under the operation of Hermitian analyticity. In flat slicing, conjugation with $k\to-k^*$ maps the Bunch--Davies contour to itself. On the complex saddle, the Euclidean cap changes and the contour is mapped to the conjugate contour. Under the operation
\begin{equation}
\label{eq:sigma}
\sigma:\ \chi\to\bar\chi,\qquad \X\to1/\bar\X,
\end{equation}
the Lorentzian segment pointwise and exchanges the south cap, $\chi=\ii y$, with the north cap, $\chi=-\ii y$. It maps $\CNB$ onto the conjugate contour $\CNB^*$, which starts at the north pole and ends on the same final slice. At the saddle the modes ~\eqref{eq:fg} have real coefficients and obey $f_{-n}(1/\X)=-f_n(\X)$. Together with $c_n^*=c_{-n}$ in~\eqref{eq:GHH}, this yields (see table \ref{tab:comparison})
\begin{equation}
\label{eq:HA}
\big[K_n(\chi)\big]^*=K_{-n}(\bar\chi),\qquad
\big[G_n(\chi,\chi')\big]^*=G_{-n}(\bar\chi,\bar\chi').
\end{equation}

Finally, we established that the state defined via eq. (\ref{eq:wave_function_operator_form}) is real. To do it, we define $\Theta$ to denote complex conjugation in the field basis,
$(\Theta\psi)(q,h)=\psi(q,h)^*$. It is antiunitary,
$\langle\Theta\phi|\Theta\psi\rangle=\langle\phi|\psi\rangle^*$ with $\Theta^2=1$,
leaves $\hat q$ and $\hat h$ invariant, and reverses the momenta,
$\Theta\hat\pi\Theta=-\hat\pi$; it is the time-reversal operator of the
minisuperspace-plus-graviton system. The following properties hold.
\begin{itemize}
\item The Hamiltonian has real coefficients and is even in the momenta, so $\Theta\hat{\mathcal H}\Theta=\hat{\mathcal H}$ and $\Theta U(N_c)\Theta=U(-N_c^*)$.
\item For real boundary data, $\Theta|q_f,h_f\rangle=|q_f,h_f\rangle$. Since $\Theta|\pi\rangle=|-\pi^*\rangle$, a momentum eigenstate is invariant only for imaginary momentum $(\pi)$. So $\Theta|{\rm NB}\rangle=|{\rm NB}\rangle$.
\end{itemize}
Utilizing the above features, we obtain
\begin{equation}
\label{eq:Gantilin}
\begin{split}
G(N_c)^*&\equiv\langle q_f,h_f|U(N_c)|{\rm NB}\rangle^*
=
\langle\Theta(q_f,h_f)|
 \Theta U(N_c)\Theta^{-1}
 |\Theta{\rm NB}\rangle
 \\
 &=
 \langle q_f,h_f|U(-N_c^*)|{\rm NB}\rangle
 =G(-N_c^*).
 \end{split}
\end{equation}
i.e.\ $G(N_c)^*=G(-N_c^*)$, and therefore the wave function is real over the contour $\mathcal{C}\in (-\infty,+\infty)$, $\Psi^*=\Psi$. This is the general statement that the no-boundary state is real.


\section{Antilinearity and optical theorem}
\label{antilinearity_compl_rot_cot}
In the previous section, we provided a general argument for the anti-linear nature of our formulation in the complex lapse plane ($N_c$) in the global de-Sitter space, and compared the present set-up with the usual $i\epsilon$ prescription that selects the vacuum. In this section we make these features explicit for the tree-level wavefunction coefficients, by working out how each Feynman rule transforms under the antilinear map $\mathcal{R}$.

\subsection{Antilinearity of the wave function coefficients}
To begin with, we define the following ($\mathcal{R}$) operation in the $N_c$-plane,
\begin{equation}
\label{eq:Frefl}
F^\#(t;N_c)\equiv\big[F(t;-N_c^*)\big]^* ,
\end{equation}
which is holomorphic in $N_c$ and replaces $F^*$ off the real axis. We call $F$ even (odd) if $F^\#=F$ ($F^\#=-F$).

The momentum condition in eq. \eqref{eq:neuman_condition} is invariant under the above operation
\begin{equation}
\label{eq:bcinv}
\frac{\dot{\bar q}(0)}{2N_c}\;\longrightarrow\;\frac{[\dot{\bar q}(0)]^*}{-2N_c^*}=-\ii^*=\ii .
\end{equation}
This is where the factor ``$\ii$" plays the role: a real initial momentum would be mapped to its negative. 
From eqs. \eqref{eq:qbar} and~\eqref{eq:S0def}, with real $q_f$, one has $s\to-s^*$, $\nu\to\nu^*$, and $\bar q$, $\dot{\bar q}$ are even while $S_0$ is odd.

The quadratic operator eq. ~\eqref{eq:modeeq} is odd, $O_a(-N_c^*)=-[O_a(N_c)]^*$, and the boundary data are mapped to themselves, so the solution of $O_aK_a=0$ is even and the Green's function is odd:
\begin{equation}\label{eq:proprefl}
K_a(t;-N_c^*)=K_a(t;N_c)^*,
\qquad G_a(t,t';-N_c^*)=-\,G_a(t,t';N_c)^* .
\end{equation}
 Because $t$ is real, $\dot K_a$ is even, and the ordering $t_<,t_>$ is preserved. The measure $N_c\,\dd t$ and every weight $w_X$ of \cref{tab:rules} carry an odd power of $N_c$ (e.g.\ $N_c^3/2\dot{\bar q}^2$, $\bar q^{\,4}/2N_c\dot{\bar q}^2$), and the angular couplings $C$, $D$, $V^K$, $E^X$ are real. Thus
\begin{equation}\label{eq:parity}
\text{even:}\ \ \bar q,\ \dot{\bar q},\ K_a,\ \dot K_a;\qquad
\text{odd:}\ \ N_c\,\dd t,\ w_X,\ G_a,\ G_Q,\ S_0 .
\end{equation}
An arbitrary tree graph has $V$ vertices and $(V-1)$ internal lines, so it acquires the sign $(-1)^V(-1)^{V-1}=-1$, and so do the homogeneous terms $J_QG_QJ_Q$. With $\psi_n=-\tfrac{\ii}{\hbar}\Gamma_n$ and $N_-=-N_+^*$,
\begin{equation}
\label{eq:ALcoeff}
\Gamma_n(-N_c^*)=-\Gamma_n(N_c)^*\quad\Longrightarrow\quad \psi_n^{\rm tree}(-N_c^*)=\psi_n^{\rm tree}(N_c)^*\quad\Longrightarrow\quad \psi_n^{\rm tree}(N_-)=\psi_n^{\rm tree}(N_+)^* ,
\end{equation}
because the coupling ($\Mp$) is real. The above equation relates the tree-level wave function coefficients at the two saddles (for a fixed set of external labels) via the antilinearity. It makes the lapse integrand symmetric under $N_c\to-N_c^*$. Time-reversal invariance of the no-boundary state gives rise to the antilinearity and reality of the wave function.

\subsection{Optical relations from complex saddles}
\label{sec:COTname}
In flat slicing, the cosmological optical theorem and the single-cut rules ~\cite{Goodhew:2020hob, Goodhew:2021oqg, Melville:2021lst,Meltzer:2021zin,Cespedes:2020xqq} follow from three ingredients: Hermitian analyticity of the propagator on the real time contour, guaranteed by the Bunch--Davies $\ii\epsilon$; real couplings; and a cut identity for the bulk-to-bulk propagator. On the complex saddle there is no real contour and no $\ii\epsilon$, and the Euclidean cap does not describe unitary evolution. All three ingredients nevertheless hold on each saddle. Complex conjugation acts as an antiholomorphic reflection of the contour, and south-pole regularity replaces the $\ii\epsilon$.

We have shown that the wave function coefficients satisfy the antilinearity $\psi_n(N_-)=\psi_n(N_+)^*$. Antilinearity by itself holds also off-shell, but the external labels are kept fixed. To derive the optical theorem, antilinearity is not enough, and one requires the following holomorphic identity, which flips the labels
\begin{equation}
  \psi_n(\{-n\};N_+)=-\psi_n(\{n\};N_-).
  \label{eq:name:holo}
\end{equation}
The above relation holds only at the saddles. For reflected labels we define $\psi_n(\{-n\};N_+)$ in two equivalent ways: by the integral along the conjugate contour $C^*_{\rm NB}$, which starts at the north pole, where $K_{-n}$ is regular and by the analytic continuation in the labels of the closed-form expressions (see sec. \ref{sec:coeffs}). 
Under $X\to1/X$ one has $f_{-n}(1/X)=-f_n(X)$, the measure $N_c dt$ changes sign, and $C^*_{\rm NB}$ is mapped to the no-boundary contour of $N_-$, ending at
$1/X_f=e^{-i\vartheta_f}$. A tree graph with $V$ vertices and $V-1$ internal lines therefore
acquires an overall sign yielding the identity in eq. (\ref{eq:name:holo}). The angular vertices remain unaffected in the flipping of the labels.
It is the combination of the antilinearity, the Hermitian analyticity and the momentum regularity condition that gives the following relation among the wave function coefficients at the Hartle-Hawking saddle
\begin{equation}
  \operatorname{Disc}\psi_n^{\rm contact}
  \equiv\psi_n^{(+)}(\{n\})+\Big[\psi_n^{(+)}(\{-n\})\Big]^*=0,
  \label{eq:name:disc}
\end{equation}
In the above, the labels are the external labels ($n_e$).
The above equation is the standard tree-level optical theorem derived at the complex no-boundary saddles.

Now we derive a similar relation among the wave-function coefficients of the exchange diagrams. To derive it, one utilizes the following cut property of the bulk-to-bulk propagator at the saddle
\begin{equation}
\label{eq:cotx:cut}
\begin{split}
&G_n(t,t')-G_{-n}(t,t')=c_n\,\big[K_n-K_{-n}\big](t)\,\big[K_n-K_{-n}\big](t'),\qquad \\
\end{split}
\end{equation}
where $c_{-n}=-c_n=c_n^*$ and defined in eq.(\ref{eq:GHH}). The time ordering drops out as $\theta(t-t')+\theta(t'-t)=1$, where $\theta(t-t')$ is the step function. The three point ($hhh$) vertex gives the source $\mathcal J_{ab}(t)=\frac{\Mp^2}{2}\,C_{abe}\,N_c\,K_aK_b$, and $\psi_{3,abe}(n_e)=-\frac\ii\hbar\int_0^1\!\dd t\;\mathcal J_{ab}(t)\,K_{n_e}(t)$.
The time weights of the cubic vertices do not depend on the internal label. Reflecting $n_e$ therefore acts only on the internal line. So, reflecting $n_e$ changes only the last factor:
\begin{equation}
\label{eq:cotx:D}
\psi_{3,abe}(n_e)-\psi_{3,abe}(-n_e)=-\frac\ii\hbar\,\mathfrak D_{ab},\qquad
\mathfrak D_{ab}\equiv\int_0^1\!\dd t\;\mathcal J_{ab}(t)\,\big[K_{n_e}-K_{-n_e}\big](t).
\end{equation}
With the TT-line rule $-\frac{4}{\Mp^2}G_e$, the $s$-channel exchange is
\begin{equation}
\label{eq:s_channel_exchange}
\psi_4^{(s)}(n_e)=\frac{4\ii}{\hbar\Mp^2}\iint_0^1\!\dd t\,\dd t'\;\mathcal J_{ab}(t)\,G_{n_e}(t,t')\,\mathcal J_{cd}(t').
\end{equation}
Reflecting $n_e$, we obtain
\begin{equation}
\label{eq:cot_one_channel}
\psi_4^{(s)}(n_e)-\psi_4^{(s)}(-n_e)=\frac{4\ii}{\hbar\Mp^2}\,c_{n_e}\,\mathfrak D_{ab}\mathfrak D_{cd}
=-\frac{P_{n_e}}{\hbar^2}\,\mathfrak D_{ab}\mathfrak D_{cd}
=P_{n_e}\Big[-\frac\ii\hbar\mathfrak D_{ab}\Big]\Big[-\frac\ii\hbar\mathfrak D_{cd}\Big],
\end{equation}
where $\mathfrak D_{ab}$ is given in ~\eqref{eq:cotx:D}.
Summing over the degenerate internal harmonics $e$ with label $n_e$ (allowed by the $SU(2)\times SU(2)$ selection rules) and over the three channels, we get
\begin{equation}
\label{eq:cotx:COT}
\Disc_s\psi_{4,abcd}^{(\sigma)}=\sum_eP_e\;\Disc_e\psi^{(\sigma)}_{3,abe}\;\Disc_e\psi^{(\sigma)}_{3,cde}+(t,u),\qquad P_e=\frac{1}{2\,\Re\psi_2^{(\sigma)}(n_e)}.
\end{equation}
For $N_-$, we have $\Disc\psi^{(-)}=[\Disc\psi^{(+)}]^*$. Since $P_e$ is real, \eqref{eq:cotx:COT} holds on both saddles. The above discussion can easily be extended to higher-point functions with more than two internal lines.

\begin{table}[h]
\centering
\begin{tabular}{|l|l|l|}
\hline
 & Complex saddle $(t,N_c)$ & Flat slicing $(\eta_*,k)$\\\hline
Conjugation & the lapse, $N_+\to N_-=-N_+^*$ & the $i\epsilon$, BD $\to$ anti-BD\\
Antilinearity & $\psi_n(N_-)=\psi_n(N_+)^*$ & 
$\psi_n^{\rm BD}(k)^* = \psi_n^{\overline{\rm BD}}(k)$ \\
Energy reflection & $n\to-n$; needs $C^*_{\rm NB}$ ($X\to1/X$), & $k\to-k^*$; stays in same $\mathbb C^-$ contour\\
& only at saddles &\\
Contact COT & $\psi^{(+)}_n(n)+[\psi^{(+)}_n(-n)]^*=0$ & $\psi_n(k)+[\psi_n(-k^*)]^*=0$\\
Exchange COT & $\psi_4(n_e)-\psi_4(-n_e)=P_e\,{\rm Disc}\,\psi_3\,{\rm Disc}\,\psi_3$ &
$\psi_4(s)+[\psi_4(-k^*,s)]^*=P_s\,{\rm Disc}\,\psi_3\,{\rm Disc}\,\psi_3$\\
\hline
\end{tabular}
\caption{Antilinearity on the complex saddle and in flat slicing.}
\label{tab:AL}
\end{table}
We refer to~\eqref{eq:name:disc} and~\eqref{eq:cotx:COT} as the saddle-by-saddle cosmological optical theorem. They have the standard form, and their derivation follows flat slicing ~\cite{Goodhew:2020hob, Goodhew:2021oqg,Melville:2021lst}; what differs is how complex conjugation acts on the time contour (\cref{tab:comparison}). In flat slicing, conjugation with $k\to-k^*$ maps the Bunch--Davies contour to itself. On the saddle, $\sigma$ exchanges the caps ~\eqref{eq:sigma}, and the relations follow from unitary evolution along the Lorentzian segment together with the time-reversal invariance of the cap state, $\Theta|{\rm CAP}\rangle=|{\rm CAP}\rangle$, which takes the place of unitarity on the cap, where the evolution is Hermitian but not unitary. They hold only at the lapse saddles, where the Hamiltonian constraint is imposed, and only for a Lorentzian final slice. Two features have no flat-slicing analogue: the relations hold only at the lapse saddles, and the reflection $n\to-n$ requires the conjugate contour $\CNB^*$ rather than staying on the original one.
\section{The lapse integration}
\label{sec:lapse_integration}
Before we delve into the computation of the wave function coefficients, let us study the lapse integral that appears in the definition of the wave function in eq. (\ref{eq:Psi}).
\begin{equation}
\label{eq:wave_fun_lapse_integration}
\begin{split}
\Psi(q_f,h_f)&=\int_{-\infty}^{+\infty} dN_c \exp\Big[-\psi_0(N_c)-\sum_{n\ge2}\frac1{n!}\,\psi_{a_1\cdots a_n}(N_c)h_{f,a_1}\cdots h_{f,a_n}\Big]\,\\
&=\int_{-\infty}^{+\infty} dN_c  \exp\Big[i\mathcal{A}(N_c)/\hbar\Big],
\end{split}
\end{equation}
where, in the second line, we have defined an effective lapse action ($\mathcal{A}(N_c)$).
\subsection{Saddle expansion}
\label{eq:saddle}
To compute the lapse integral in the saddle point approximation, we write the exponent as $\mathcal A(N_c)=S_0(N_c)+\tfrac12\Gamma_{2,ab}(N_c)h_ah_b+\dots$. The background $S_0(N_c)$ has saddle $N_\sigma$ with $S_0'(N_\sigma)=0$. Upon extremizing the total exponent in $N_c$ shifts the saddle by $\delta N_\sigma=-\partial_N\Gamma_{2,ab}h_ah_b/(2S_0'')$.  Substituting this back, we get
\begin{equation}
\label{eq:eff_action_back_sadd}
\mathcal A\big(N_\sigma+\delta N_\sigma\big)=\mathcal A(N_\sigma)+\tfrac12S_0''\,\delta N^2+\tfrac12\Gamma'_{ab}h_ah_b\,\delta N+O(h^5)
=\mathcal A(N_\sigma)-\frac{(\Gamma'_{ab}h_ah_b)^2}{8S_0''}+O(h^5).
\end{equation}
Symmetrizing $\Gamma'_{ab}\Gamma'_{cd}$ over the 24 orderings, each of the three pairings appears eight times. This correction is of order $h^4$. This adds the following contribution to the four-point wave function coefficient $\psi_n=-i\Gamma_n/\hbar$

\begin{equation}
\label{eq:lapse}
\psi^N_{4,abcd}=\frac{i}{\hbar}\frac{\Gamma'_{ab}\Gamma'_{cd}+\Gamma'_{ac}\Gamma'_{bd}+\Gamma'_{ad}\Gamma'_{bc}}{S_0''}\Big|_{N_\pm},\qquad \Gamma'_{ab}\equiv\partial_{N_c}\Gamma_{2,ab},
\end{equation}
which is nonzero only for pairwise-equal labels. This is the contribution arising from fluctuations in the lapse. This affects the four-point wave function coefficients. Hence, we define
\begin{equation}
\label{eq:total_four_point_coefficinets}
\tilde{\psi}_2=\psi_2,\qquad \tilde{\psi}_3=\psi_3\qquad\tilde{\psi}_4=\psi_4+\psi_4^N.
\end{equation}
There is no correction to the two- and three-point coefficients. We will utilize these modified coefficients to compute the wave function of the universe by performing the lapse integration using the Picard-Lefschetz method.
\begin{figure}[hbtp]
\centering
\subfigure[\,\,Lorentzian Regime]{\includegraphics[width=0.42\linewidth]{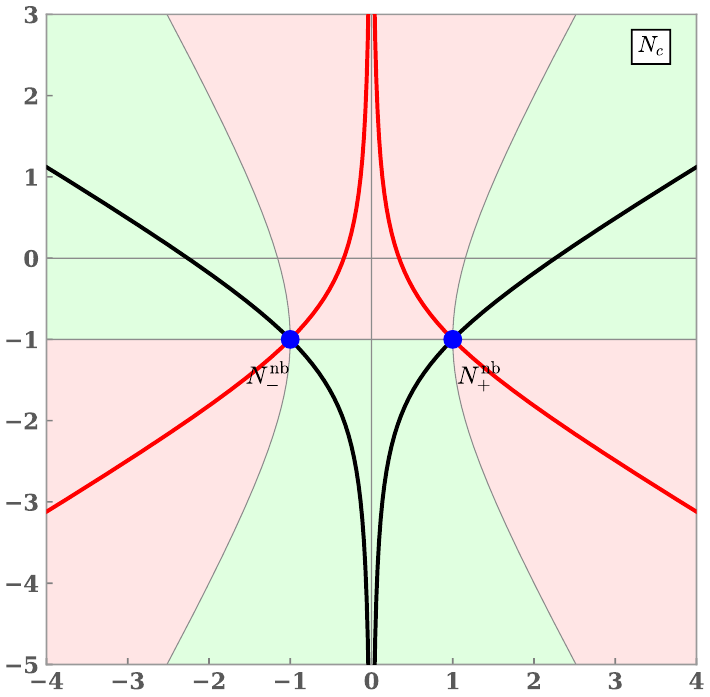}}
\,\,\,\,\,\,
\subfigure[\,\,Euclidean Regime]{\includegraphics[width=0.42\linewidth]{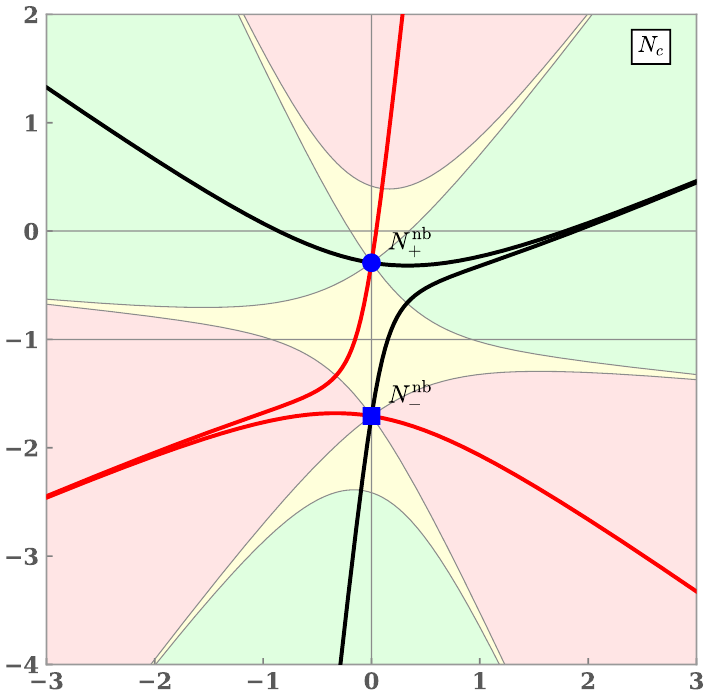}}
\caption{The PL plot shows the relevant saddles (Blue dots) and the irrelevant saddle (Blue square) in two different regimes. a) $q_f>3/\Lam$, Lorentzian phase $q_f=2,\Lam=3$, b) $q_f<3/\Lam$, Euclidean phase, with $q_f=0.5,\Lam=3$. As explained in the main text, we complexify Newton's constant $G_N=|G_N|e^{i\theta},\theta=-\pi/10$ to resolve the Stokes degeneracy that appears between the saddles. Steepest descent lines are plotted in black, while the ascent lines are plotted in red. We have included the superscript $\rm nb$ to denote the no-boundary.}
\label{fig:relevant saddle}
\end{figure}

\subsection{Complex $G_N$ and PL relevance}
\label{sec:complex_GN}
To compute the relevant saddles in the wave function, we utilize the Picard-Lefschetz method. The relevant saddles in the Lorentzian regime ($H^2 q_f>1$) are the $N_\pm$, while in the Euclidean regime, it is only $N_+$, which contributes to the integral, see fig.(\ref{fig:relevant saddle}). As we discussed the wave function coefficients satisfy the antilinearity property, as a result, in the Euclidean regime the saddles lie on the Stokes ray. Computing the relevant saddle requires breaking antilinearity, which can be achieved by complexifying the Newton's constant ($G_N=|G_N|e^{i\theta},\,|\theta|\ll1$). Once the relevant saddle is determined, the wave function, as defined in eq. (\ref{eq:wave_fun_lapse_integration}) becomes
\begin{equation}
\label{eq:Psisaddles}
\Psi[q_f,h_f]\simeq
\begin{cases}
\displaystyle\sum_{\sigma=\pm}\sqrt{\frac{2\pi\hbar}{12\kappa H^2x_f}}\;\ee^{\pm\ii\pi/4}\exp\Big[-\psi_0(N_\sigma)-\sum_{n\ge2}\frac1{n!}\tilde\psi_n(N_\sigma)h_f^n\Big], & H^2q_f>1\ \ ,\\[14pt]
\displaystyle\sqrt{\frac{2\pi\hbar}{12\kappa H^2|x_f|}}\;\exp\Big[-\psi_0(N_+)-\sum_{n\ge2}\frac1{n!}\tilde\psi_n(N_+)h_f^n\Big], & H^2q_f<1\ \ ,
\end{cases}
\end{equation}
with $x_f=\sqrt{H^2q_f-1}$ and $-\psi_0(N_\pm)=\frac{4\kappa}{\hbar H^2}\big(1\mp\ii x_f^3\big)$.

We emphasize that the saddle of the full exponent is $N_*=N_\sigma+\delta N_\sigma$, so the thimble leaves it in the direction $\theta_\sigma(h)=\frac\pi4-\frac12\arg\mathcal A''(N_*)$. Its modulus and phase combine into the holomorphic prefactor $\sqrt{2\pi\ii\hbar/\mathcal A''(N_*)}$. However, the tilt of the thimble therefore carries no factor $1/\hbar$: it is the one-loop correction to $\psi_2$ and does not affect the tree-level coefficients $\tilde\psi_n$ in ~\eqref{eq:Psisaddles}. For small $h_f$, the saddles move continuously and cross no Stokes line, so the multiplicities $(n_+,n_-)$ are unchanged. By antilinearity, the wave function  $\Psi$ remains real.

\subsection{Antilinearity breaking and its consequences}
\label{sec: regulator_optical_break}
In the Picard-Lefschetz computation, determining the relevant saddle often requires breaking the antilinearity of the lapse integrand. It can be achieved by slight complexification of the coupling of the theory, like the Newton's constant ($G_N$). In the special boundary condition of Neumann at $t=0$, this is required only in the Euclidean regime, while it can sometimes also appear in the Lorentzian regime, for example, the initial Robin condition; see \cite{Ailiga:2023wzl, Ailiga:2025resolving, Ailiga:2024wdx, Ailiga:2024mmt}. In this section, we explore its consequences for the wave function coefficients in both regimes.

Every vertex carries $1/G_N\to\ee^{-\ii\theta}$ and every internal line carries $G_N\to\ee^{+\ii\theta}$. Any tree diagram has $V$ vertices and $(V-1)$ internal lines. The lapse term $(\partial_N\Gamma_2)^2/S_0''$ also scales in a similar way. Hence, one has only one factor of $1/G$ in the tree diagrams. In this process, the saddles remain unaffected. Therefore 
\begin{equation}
\label{eq:Gdef}
\frac{1}{G_N}\to\frac{\ee^{-\ii\theta}}{|G_N|}\qquad\Longrightarrow\qquad \psi_n^{{
\rm tree
},\,\theta}(N_\pm)=\ee^{-\ii\theta}\psi_n^{\rm tree}(N_\pm)\quad \forall\, n
\end{equation}
The consequences of the above rotation are the following:
\begin{itemize}
\item \emph{(a) Broken $\AL$.} $\psi_n^{\theta,(-)}-(\psi_n^{\theta,(+)})^*=-2\ii\sin\theta\,\psi_n^{(+)*}$.
\item \emph{(b) Broken COT on each saddle.} For contact graphs and $\psi_2$, Hermitian analyticity gives
\begin{equation}\label{eq:DiscG}
\Disc\psi^{\theta}=\ee^{-\ii\theta}\psi(n)+\ee^{\ii\theta}\psi(-n)^*=-2\ii\sin\theta\;\psi(n)\neq0 .
\end{equation}
This is the gravitational version of the statement that a non-Hermitian coupling violates the optical relations ~\cite{Goodhew:2021oqg}. Here, a complex rotation of $G$ makes the coupling non-Hermitian. This also affects the exchange diagram through the $P_e$ in eq. (\ref{eq:cotx:COT}). 
\end{itemize}

\textbf{Bound on $\theta$:}  To derive the bound on $\theta$, which is the allowable rotation, we compute the two-point function from the tree expansion in eq. (\ref{eq:Siter}), see also sec. \ref{sec:psi2}. It is given by $-i/\hbar$ times the second term in the expansion. With the complex rotation, the real part of it is given by ($M_{\rm Pl}^2=1/8\pi G$)
\begin{equation}
\label{eq:Ptheta}
\operatorname{Re}\psi_2^{\theta,(\pm)}=\frac{c\,(n^2-1)(1+x_f^2)}{n^2+x_f^2}\big(n\cos\theta\pm x_f\sin\theta\big),\qquad P_n^{\theta,(\pm)}=\frac{P_n}{\cos\theta\pm(x_f/n)\sin\theta},
\end{equation}
where, $c=|\Mp|^2/4\hbar H^2$.
For $\theta>0$ the saddle $N_-$, which is the one the deformation \emph{enhances}, loses normalizability for every mode with $n<x_f\tan\theta$. For $\theta<0$ the same happens to $N_+$. The favored saddle is always the destabilized one. Normalizability of all modes on both saddles requires that the denominator of $P_n^{\theta,\pm}$ doesn't hit any pole and always remains positive. This puts the following bound on the allowable complex rotation ($\theta$)

\begin{equation}
\label{eq:normbound}
\tan|\theta|<\frac{3}{x_f}\quad\overset{\text{small }\theta}{\Longrightarrow}\quad|\theta|<\frac{3}{x_f}.
\end{equation}
where, $x_f=\sqrt{q_f H^2-1}$.
This is an exact necessary condition for gravitons. In the Euclidean regime, $x_f$ becomes purely imaginary, and the above bound doesn't apply. In this regime $\psi_2(N_+)$ is positive definite and hence the similar normalizability of $\ee^{-\ii\theta}\psi_2$ requires $|\theta|<\pi/2$. Hence, in the Lorentzian regime, one obtains a stricter bound $\tan|\theta|<3/x_f$, which
tends to zero at late times. 

In the absence of $\theta$, both the saddles have the same weight, as $|S_0(N_\pm)|$ is the same. However, for non-zero $\theta$, two branches have different weights. Defining $\Psi_\pm= e^{iS_0(N_\pm)/\hbar}$, we get the ratio between the two branches as (restoring $G_N$ and $\hbar$)
\begin{equation}
\label{eq:branch_weight}
\frac{|\Psi_+|^2}{|\Psi_-|^2}=\exp\biggl(-\frac{2\pi x_f^3\sin\theta}{G_N\hbar H^2}\biggr).
\end{equation}
Imposing that the branch ratio doesn't grow exponentially for large $x_f$ for either sign of $\theta$, we require
\begin{equation}
\label{eq:bound_2}
|\theta|\ll \frac{|G_N|\hbar H^2}{2\pi x_f^3}\sim \frac{1}{S_{\rm dS}x_f^3},\quad S_{\rm dS}=\frac{\pi}{|G_N|\hbar H^2},
\end{equation}
where, $S_{\rm dS}$ is the de-Sitter entropy. The above bound in eq. (\ref{eq:bound_2}) is stronger in the large universe than eq. (\ref{eq:normbound}), which decreases as $1/x_f^3$ rather than $1/x_f$. A similar bound on the complex regulator has been observed before in \cite{Ailiga:2025resolving}.

\section{Tree-level coefficients at complex saddles}
\label{sec:coeffs}
In this section, we compute the tree-level wave function coefficients $\psi_2,\psi_3,\psi_4$ directly at the complex no-boundary saddles using the vertices and the propagators derived in sec. \ref{sec:rules}. This yields the tree-level effective action. We compute in the global slicing of the de Sitter background, and then take the flat limit. Finally, we show that these satisfy the optical theorem as derived in the above section.

\subsection{Two-point coefficient}
\label{sec:psi2}

To set the stage, we first compute the two-point wave function coefficients $\psi_2(N_c)$ for the free theory. According to the expansion of the tree-level action as done in sec. (\ref{sec:tree_expansion}), the two-point function receives contributions only from the surface terms. This can be expressed in terms of a single bulk-to-boundary propagator as
\begin{equation}
\label{eq:two_point_function}
\psi_{2,ab}(N_c)=-\frac{i}{\hbar}\Gamma_{2,ab}=-i\frac{M_{Pl}^2}{4\hbar}\frac{q_f^2}{N_c}\dot{K}_a(1;N_c)\delta_{ab}.
\end{equation}
where $a,b$ are the external graviton labels on the final hypersurface. 
With eq. \eqref{eq:K} this gives the closed form
\begin{equation}
\label{eq:psi2N}
\psi_{2,ab}(N_c)=\frac{\Mp^2}{4H^2\hbar}\,\,\nu\,\lambda_{l_a}\,(1+x_f^2)\;\frac{1+\rho\,\ee^{-2\ii\xi\chi_f}}{(\nu\xi-\ii s(1))-\rho\,(\nu\xi+\ii s(1))\,\ee^{-2\ii\xi\chi_f}} \delta_{ab}.
\end{equation}

Let us first evaluate it at the saddles; we set $\nu=1$ and $\rho=0$. This yields
\begin{equation}
\label{eq:Gamma2HH}
\begin{split}
&\psi_{2,ab}(N_\pm)=\frac{\Mp^2}{4H^2\hbar}\,\frac{\lambda_l(\pm i\tan\vt+ n)}{n^2\cos^2\vt+\sin^2\vt}\delta_{ab},\qquad
\text{with},\qquad \re\psi_{2,ab}\biggl|_{\rm HH}>0.
\end{split}
\end{equation}
This reproduces the known result of the positivity of the two-point function ~\cite{Mallik:2026iai}. At late times, one obtains a locally divergent phase
\begin{equation}\label{eq:Gamma2late}
\psi_{2,ab}(N_\pm)=\frac{\Mp^2}{4H^2\hbar}\Big[\pm i\frac{\lambda_l}{\delta}+\,n\lambda_l+O(\delta)\Big],
\end{equation}
which is a local divergent phase ($\propto\lambda_l$, from $\int\!\sqrt\gamma\,{}^{(3)}\!R$) together with the width $n(n^2-1)$ of the global Euclidean vacuum ~\cite{Halliwell:1984eu, Higuchi:2002sc}. The off-shell expression for the two-point function in eq. (\ref{eq:psi2N}) is also required in the computation of the $\psi_4$, through the eq. (\ref{eq:lapse}).

\subsection{Three-point coefficient}
\label{sec:psi3}

Now we compute the first non-trivial three-point wave function coefficient ($\psi_3(N_c)$). 
\begin{figure}[hbtp]
    \centering
    \includegraphics[width=0.4\linewidth]{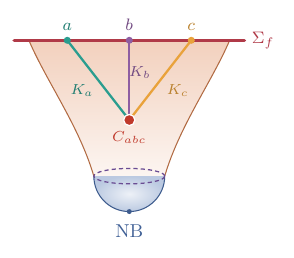}
    \caption{Three-point tree-level wave function coefficient. $(a,b,c)$ are the external states.}
    \label{fig:three-point}
\end{figure}
There is no cubic time-derivative vertex, so a single time integral controls $\psi_3$. From the expansion in eq. (\ref{eq:Siter}), we obtain
\begin{equation}
\label{eq:Gamma3}
\psi_{3,abc}(N_c)=-\frac{i\Mp^2}{2\hbar}\,C_{abc}\,I_{abc}(N_c),\qquad I_{abc}=\int_0^1\!N_c\dd t\,K_aK_bK_c.
\end{equation}
For the external levels $(n_1,n_2,n_3)$, we define $\Omega=\sum n_r$, $\sigma_2=n_1n_2+n_2n_3+n_3n_1$ and $\sigma_3=n_1n_2n_3$. In terms of $\X\equiv\ee^{\ii\chi}$, each mode is algebraic. The integrand can be written as the total derivative of $\Phi_{n_1n_2,n_3}(\X)$. Changing the integral from $t$ to $\X$, we obtain
\begin{equation}
\label{eq:I3N}
\begin{split}
&I_{abc}(N_c)=\frac{\nu}{2\ii H^2\prod_rL_r(\chi_f)}\sum_{\varsigma\in\{\pm\}^3}\Big(\prod_{\varsigma_r=-}\rho_r\Big)\Big[\Phi_{\varsigma_1\xi_1,\varsigma_2\xi_2,\varsigma_3\xi_3}\Big]_{\chi_0}^{\chi_f},\\
\text{where,} \quad&\Phi_{n_1n_2n_3}=\frac{\X^{\Omega-1}(Q_0+Q_1\X^2+Q_2\X^4)}{1+\X^2}\\
&Q_0=\frac{\sigma_3+\sigma_2+\Omega+1}{\Omega-1},\quad Q_1=\frac{2(\Omega\sigma_3-\Omega^2+\sigma_2+3)}{\Omega^2-1},\quad Q_2=\frac{\sigma_3-\sigma_2+\Omega-1}{\Omega+1}.
\end{split}
\end{equation}
with $\Phi$ evaluated at $\X=\ee^{\ii\chi}$. Each off-shell leg is a two-term combination $f_{\xi}+\rho f_{-\xi}$, so $I_{abc}(N)$ is a sum over eight sign choices. The signed combinations $\sum_r\varsigma_r\xi_r$ are the analogues of the partial energies of a Bogoliubov initial state: off-shell, the Dirichlet condition at a finite initial slice acts as a non-Bunch--Davies state with Bogoliubov weight $\rho(N_c)$.

At the no-boundary saddles, only $\varsigma=(+++)$ survives, and the above expression simplifies, yielding to 
\begin{equation}
\label{eq:I3HH}
\psi_{abc}(N_\pm)\biggr|_{\rm HH}=-\frac{\Mp^2 C_{abc}\Phi_{n_1n_2n_3}(\X_{f,\pm})}{4 H^2\hbar\prod_rf_{n_r}(\vt)_\pm}.
\end{equation}

Let us first consider the late-time behaviour of it, which corresponds to $\delta\to0$,
\begin{equation}
\label{eq:FS3}
\begin{split}
&\psi_{3,abc}(N_\pm)=\frac{\Mp^2 C_{abc}}{2H^2\hbar}\Big[\mp \frac i\delta +F_{S^3}+O(\delta)\Big],\\
\text{where,}\quad&F_{S^3}=\frac{\sigma_3+\Omega\sigma_2-\Omega^3+3\Omega}{\Omega^2-1}
\end{split}
\end{equation}
The divergence multiplies the local cubic vertex and is a phase of $\Psi$. The rest gives the real finite part. $F_{S^3}$ is non vanishing in the late time while the $O(\delta)$ yields the finite size effect.
For sign flipped labels ($-n_1,-n_2,-n_3$), we get $F_{S^3}(-n_1,-n_2,-n_3)=-F_{S^3}(n_1,n_2,n_3)$.

Now, let us consider the flat-slicing limit. This corresponds to $n_r=Rk_r$ and $R\to\infty$. The late-time and flat-slicing limits are distinct. The limit $\delta\to0$ at fixed $n$ retains
the curvature, because a mode of label $n$ is frozen at horizon crossing, $n\cos\vt\sim1$, when
the sphere is only $\sim n$ Hubble radii across; the subsequent flattening of the background
does not erase this imprint, which appears as the $\mathcal O(n^{-2})$ difference between
$F_{S^3}$ and $RF_{\rm flat}$. The flat-slicing limit instead selects modes that cross the
horizon on an effectively flat slice. Taking the limit, we get
\begin{equation}
\label{eq:MP}
\begin{split}
&\frac{F_{S^3}}R\longrightarrow-k_T+\frac{\sfe_2}{k_T}+\frac{\sfe_3}{k_T^2},\\
\text{where,}\quad& \sfe_2=k_1k_2+k_2k_3+k_1k_3,\quad \sfe_3=k_1k_2k_3,\quad k_T=k_1+k_2+k_3
\end{split}
\end{equation}
which is exactly the Maldacena-Pimentel result as quoted in \cite{Maldacena:2011nz, Bonifacio:2022vwa}, including the sign. The corrections are $O(R^{-2})$. The global result is the exact finite-curvature, finite-time completion of the Einstein shape, in which the total-energy poles $k_T^{-1}$ and $k_T^{-2}$ are resolved into \emph{simple} poles at $l_T=-2,-4$ ($\Omega=\pm1$).


\subsection{Four-point coefficient}
\label{sec:psi4}
Now we compute the four-point wave function coefficients. As found in the expansion in eq. (\ref{eq:Siter}), At four points, there are both the contact and exchange diagrams. The contact/local diagrams receive contributions from three types of vertices: spatial, kinetic, and constraint. Splitting the various parts, we write the four-point function as 
\begin{equation}
\label{eq:four point split}
\psi_4=\psi_4^{\rm local}+\psi_4^{\rm ex}+\psi_4^{Q},
\end{equation}
where we have suppressed the levels.
The first term refers to the local vertices involving a single time integral. The second term is the exchange contribution and has a bulk-to-bulk propagator and involves two time integrals. The last term encodes the effects of the scale-factor/homogeneous background fluctuation ($Q$). The last term appears as the wave function coefficients in eq. (\ref{eq:Psi}) is defined including a path integral over the background. In the following, we compute each of the pieces in eq. (\ref{eq:four point split}) at the complex no-boundary saddles.
\begin{figure}[hbtp]
    \centering
    \subfigure[Spatial vertex]{\includegraphics[width=0.35\linewidth]{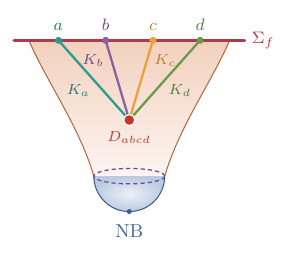}}
    \subfigure[kinetic vertex]{\includegraphics[width=0.35\linewidth]{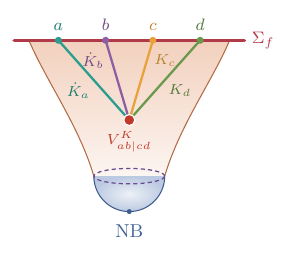}}
    \caption{Spatial and kinetic vertices to the tree-level wave function coefficient}
    \label{fig:four-point}
\end{figure}

\subsubsection{Contact terms}
\label{sec:contact}
In this section, we compute $\psi_4^{\rm local}$. It receives three different kinds of contributions. From the tree expansion in eq. (\ref{eq:Siter}), we get
\begin{equation}\label{eq:Gamma4loc}
\psi^{\rm local}_{4,abcd}=-\frac{i\Mp^2}{2\hbar}\Big[D_{abcd}\,I_{abcd}+\sum_{(ab|cd)}V^K_{ab|cd}\,I^{\rm kin}_{ab|cd}+V_{abcd}^{\rm con}\Big].
\end{equation}
The time integrals in the first two terms, defined in eq. (\ref{eq:timeints}), are elementary and can be computed at the no-boundary saddles ($N_\pm$), yielding 
\begin{align}
I_{abcd}^\pm&=-\frac{8i\,w_f}{H^2}\,
\frac{1}{\prod_{r}A_{n_r}(w_f)}\biggl(\dfrac{4}{1+w_f}+a_0+a_1w_f+a_2w_f^2\biggr),\nonumber\\
I^{\rm kin,\pm}_{ab|cd}&=\frac{4i\lambda_a\lambda_b\,w_f}{H^2}\,
\frac{1}{\prod_{r}A_{n_r}(w_f)}\biggl(\dfrac{(n_c+1)(n_d+1)}{\Omega-2}+\dfrac{2(n_cn_d-1)\,w_f}{\Omega}
+\dfrac{(n_c-1)(n_d-1)\,w_f^2}{\Omega+2}\biggr),\label{eq:quartic_time_integral}\\
&\text{where},\quad a_0=\frac{\prod_r(n_r+1)}{2(\Omega-2)}-4,\qquad
a_1=\frac{\sigma_4-\sigma_2+2\Omega-3}{\Omega},\qquad
a_2=\frac{\prod_r(n_r-1)}{2(\Omega+2)},\nonumber
\end{align}
where $w_f=w_{f,\pm}$ evaluated at the two saddles, $A_n(w)=(n+1)+(n-1)w$, $w_f=X_f^2$, $\Omega=\sum_{r=1}^4n_r$ and $\sigma_k$ are the
elementary symmetric polynomials of $(n_a,n_b,n_c,n_d)$. The above integrals are rational functions of $w_f$.

The constraint section $V^{\rm con}_{abcd}$ is a sum of angular couplings $E^{XY}_{ab|cd}$ times six single time integrals ~\eqref{eq:Ieff_main}. All six time integrals are elementary at the saddles, which we have evaluated in appendix \ref{app:conintegrals}. All these diagrams are regular and have no late-time divergences.

Let us now focus on the late-time behaviour ($\delta\rightarrow 0$) of the time integrals for
the quartic spatial and kinetic vertices,
\begin{gather}
I_{abcd}=\frac{1}{H^2\delta}-\frac{\ii}{H^2}\Ka_4+O(\delta),\qquad
\Ka_4=\Omega-3-\frac{a_0}{2}+\frac{a_1}{2}-\frac{a_2}{2},\notag\\
I^{\rm kin}_{ab|cd}=-\frac{\ii\lambda_a\lambda_b}{4H^2}\Big[\frac{(n_c+1)(n_d+1)}{\Omega-2}
-\frac{2(n_cn_d-1)}{\Omega}+\frac{(n_c-1)(n_d-1)}{\Omega+2}\Big]+O(\delta),
\label{eq:Ikinlate}
\end{gather}
where $\Omega=\sum_{r=1}^4 n_r$ and $a_0,a_1,a_2$ are given in \eqref{eq:quartic_time_integral}.
Only the contact diagrams with spatial vertices have $1/\delta$ late-time divergence.

\emph{Flat-slicing limit.} For $n_r=Rk_r$, $R\to\infty$, 
the contact spatial and kinetic vertices, we obtain
\begin{equation}
\label{eq:K4flat}
\frac{\Ka_4}R\to k_T-\frac{\sfe_2}{k_T}-\frac{\sfe_3}{k_T^2}-\frac{2\sfe_4}{k_T^3},\qquad
I^{\rm kin}\to-\frac{\ii R^3}{H^2}\,\frac{k_a^2k_b^2\,[k_T^2+k_T(k_c+k_d)+2k_ck_d]}{k_T^3},
\end{equation}
which agrees with \cite{Bonifacio:2022vwa}, (see eqs.~(3.15) and (3.16)). The cubic and quartic total-energy poles become simple poles at $l_T=-2,-4,-6$. For the constraint vertices, similarly we recover the results of \cite{Bonifacio:2022vwa}, see appendix \ref{app:conintegrals}.


\subsubsection{Graviton exchange}
\label{sec:exchange}
\begin{figure}[hbtp]
    \centering
    \subfigure[s-channel]{\includegraphics[width=0.30\linewidth]{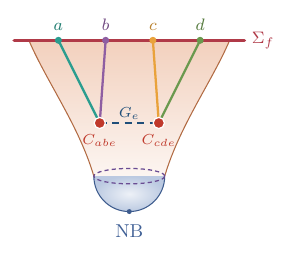}}
    \subfigure[t-channel]{\includegraphics[width=0.30\linewidth]{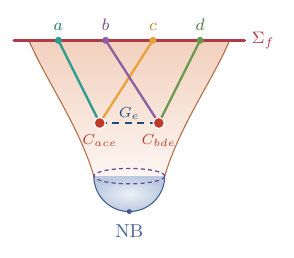}}
   \subfigure[u-channel]{\includegraphics[width=0.30\linewidth]{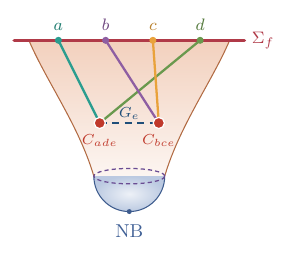}}
    \caption{Various channels of the graviton four-point exchange diagrams. Dashed line is the bulk-to-bulk propagator, and the solid lines are bulk-to-boundary propagators.}
    \label{fig:exchange_plot}
\end{figure}

Let us now consider the exchange diagrams contributing to $\psi_4$. These have two cubic vertices connected with a bulk-to-bulk propagator; see fig (\ref{fig:exchange_plot}). It is given by

\begin{equation}
\label{eq:Gamma4ex}
\begin{split}
&\psi^{\rm ex}_{4,abcd}=\frac{i}{\hbar}\Mp^2\sum_e\Big[C_{abe}C_{cde}\,I_{ab|cd;e}+C_{ace}C_{bde}\,I_{ac|bd;e}+C_{ade}C_{bce}\,I_{ad|bc;e}\Big],\\
\text{where},\quad& I_{ab|cd;e}=\iint\!N\dd t\,N\dd t'\,K_aK_b(t)\,G_e(t,t')\,K_cK_d(t').\notag
\end{split}
\end{equation}
The above time integral can be expressed in terms of three-point
\begin{equation}
\label{eq:Iexch_phi}
I_{ab|cd;e}=c_e\Big[I_{abe}\,I_{cde}-\mathcal J_{ab|cd;e}\Big],
\end{equation}
where $I_{abe}=\Phi_{n_an_bn_e}(\X_f)/[2\ii H^2f_{n_a}f_{n_b}f_{n_e}(\vt)]$ is the cubic integral ~\eqref{eq:I3N} at the saddle, with the internal leg treated as external. The first term is the boundary image of the propagator, a product of two three-point integrals. The second is the time-ordered product of the two vertices, the later one carrying the flipped internal label:
\begin{equation}
\mathcal J_{ab|cd;e}=\frac{1}{(2\ii H^2)^2\,f_{n_e}f_{-n_e}\prod_{r}f_{n_r}(\vt)}
\int_0^{\X_f}\!\Big[\Phi_{n_an_bn_e}\,\dd\Phi_{n_cn_d,-n_e}+\Phi_{n_cn_dn_e}\,\dd\Phi_{n_an_b,-n_e}\Big],
\end{equation}
with $\dd\Phi_{n_1n_2n_3}=\X^{\Omega-2}\prod_rA_{n_r}(\X^2)\,\dd\X/(1+\X^2)^2$ the integrand~\eqref{eq:I3N} for signed labels. Only this integrand enters for the flipped label, so the term is regular even when $l_e=l_a+l_b$, where the primitive $\Phi_{n_an_b,-n_e}$ itself has a pole. The iterated integral is elementary. Performing it, we obtain 
\begin{equation}
\label{eq:exchage_integral_total}
\begin{split}
&I_{ab|cd;e}=\frac{\ii\,w_f}{H^2n_e\lambda_e(1+w_f)^2}\,
\frac{2A_{-e}Q_{abe}Q_{cde}-A_eS_{ab|cd;e}}{A_eA_aA_bA_cA_d}\bigg|_{w_f},\\
 &S_{ab|cd;e}(w)
=\frac{\rho_0}{2}+\Big(\rho_1-\frac{p-1}{2}\rho_0\Big)(1+w)+(1+w)^2\sum_{k=3}^{5}\rho_k\sum_{i=0}^{k-3}\binom{k-3}{i}\frac{w^{i}}{p+i+1},
\end{split}
\end{equation}
where $\rho_k$ are the Taylor coefficients of $\{A_{-e}(x)\big[A_c(x)A_d(x)\,Q_{abe}(x)+A_a(x)A_b(x)\,Q_{cde}(x)\big]\}$ around $x=-1$ and $p=l_T/2=\frac12(l_a+l_b+l_c+l_d)$ and $Q(x)=Q_0+Q_1 x+Q_2 x^2$.

Note that the time integral in eq. (\ref{eq:exchage_integral_total}) is again a rational function of $w_f$. Its numerator has a double zero at $w_f=-1$, so the $(1+w_f)^{-2}$ of the boundary image cancels against the time-ordered term. Hence, at late times ($w_f\to-1$) the exchange tends to a finite, purely imaginary rational number; there is no $1/\delta$ and no $\log\delta$, and $\psi_4^{\rm ex}$ is real.

To get the late time limit, write $y=1+w_f$. Then $A_n=2+(n-1)y$, $A_{-e}=2-(n_e+1)y$ with $q_1=Q_1-2Q_2$, $q_2=Q_2$.
The late time limit $y\to 0$ yields,
\begin{equation}
\label{eq:late_limit_exchange}
\begin{split}
&I_{ab|cd;e}\xrightarrow{y\to0}-\frac{\ii M_2}{32H^2n_e\lambda_e}+\mathcal{O}(y),\quad\\
\text{where}\quad&M_2=16(q_2^{abe}+q_2^{cde})+4q_1^{abe}q_1^{cde}-16n_e(q_1^{abe}+q_1^{cde})+32n_e(n_e-1)-2S_2 \\
&S_1=8(q_1^{abe}+q_1^{cde})-32n_e,\qquad
S_2=\sum_{k=3}^{5}\frac{(k-3)!\,\rho_k}{(p+1)\cdots(p+k-2)}.
\end{split}
\end{equation}
In the flat limit, the finite part reproduces \cite{Bonifacio:2022vwa}; see Appendix \ref{sec:exch_flat}. The poles of ~\eqref{eq:exchage_integral_total} sit at negative angular momenta. The total-energy poles are at $l_T=-2,-4,-6$, from $(p+1)(p+2)(p+3)$ in $S$. The partial-energy poles, at $\Omega_{abe}=\pm1$ and $\Omega_{cde}=\pm1$, arise when the earlier vertex approaches the south pole (see Sec.~\ref{sec:poles_of_coefficients}). The kernel is regular at the stretched configurations $l_e=l_a+l_b$, the $S^3$ counterpart of folded kinematics $s=k_a+k_b$. The primitive $\Phi_{n_an_b,-n_e}$ has a pole there, but only its integrand enters $J$. The absence of folded singularities is the signature of an initial state. Finally, it is easy to check that the exchange optical relation eq. ~\eqref{eq:cot_one_channel} is satisfied for eq. (\ref{eq:Iexch_phi}).



\subsubsection{The contribution from the homogeneous background fluctuation}
\label{sec:homog}  
In this section, we compute the contribution that arises in the quartic wave function coefficients from the path integral over the background ($q$). If the background is held fixed, then this contribution drops out. This accounts for fluctuations in the homogeneous background ($Q$), which is the homogeneous part of the metric. It is given by
\begin{equation}
\label{eq:Q_fluctuation}
\psi_{abcd}^Q=-\frac{i}{\hbar}\biggl[\delta_{ab}\delta_{cd}\,\gamma^Q_{ac}+\delta_{ac}\delta_{bd}\,\gamma^Q_{ab}+\delta_{ad}\delta_{bc}\,\gamma^Q_{ab}\bigg],
\end{equation}
which is non-zero only for pairwise-equal labels. This follows from the orthonormality of the harmonics, $\int\!\sqrt\rho\,G^aG^b=\delta^{ab}$. Evaluating the double integrals as in eq. (\ref{eq:Siter}) with $J_Q$ and $G_Q$, we obtain 
\begin{equation}
\label{eq:double_integral}
\tfrac12\iint\dd t\,\dd t'\,J_Q(t)\,G_Q(t,t')\,J_Q(t')=\frac{N_c}{6\kappa}\int_0^1\dd t\,\mathcal F(t)^2 ,
\end{equation}
where we define $\mathcal F(t)=\int_0^t\dd t'\,J_Q(t')$.
At the saddle, the inner integral is elementary. Combining everything, we get
\begin{equation}
\label{eq:GammaQint}
\begin{split}
&\gamma^{Q}_{ab}=\frac{\ii\Mp^2\lambda_a^2\lambda_b^2}{192\,V_3H^2\,F_a(w_f)^2F_b(w_f)^2}\int_0^{w_f}\!\frac{P_a(w)P_b(w)}{(1+w)^2}\,\dd w .\\
\text{where} \qquad &P_a(w)=\frac{w^{n_a-1}}{n_a-1}+\frac{2w^{n_a}}{n_a}+\frac{w^{n_a+1}}{n_a+1}
\end{split}
\end{equation}
Evaluating the above integral, we get
\begin{equation}
\label{eq:GammaQ}
\begin{split}
&\gamma^{Q}_{ab}=\frac{\ii\Mp^2\lambda_a^2\lambda_b^2}{12\,V_3H^2\,A_a(w_f)^2A_b(w_f)^2}\Big[\tau_{ab}(w_f)-\frac{P_a(w_f)\,P_b(w_f)}{(1+w_f)w_f^{n_a+n_b-2}}\Big]\;\\
\text{where},\qquad& \tau_{ab}(w)=\frac{A}{m-2}+\frac{(A+2C)\,w}{m-1}+\frac{(2C+B)\,w^2}{m}+\frac{B\,w^3}{m+1}\\
&m=n_a+n_b, \quad A=\tfrac1{n_a-1}+\tfrac1{n_b-1},\quad B=\tfrac1{n_a+1}+\tfrac1{n_b+1} \quad C=\tfrac1{n_a}+\tfrac1{n_b}.
\end{split}
\end{equation}
At late times, $\delta\to0$, $w_f\to-1$, with $A_a(-1)=2$ and $1/(1+w_f)=-\ii/(2\delta)+\tfrac12+O(\delta)$. Hence
\begin{equation}
\label{eq:GQlate}
\gamma^Q_{ab}\xrightarrow{\ \delta\to0\ }-\frac{\Mp^2\lambda_a\lambda_b}{96\,V_3H^2\,n_an_b\,\delta}
+\frac{\ii\Mp^2\lambda_a\lambda_b}{96\,V_3H^2\,n_an_b}\Big[\tfrac12\,n_an_b\lambda_a\lambda_b\,\tau_{ab}(-1)-1\Big]+O(\delta).
\end{equation}
The divergent term is real in $\gamma_{ab}$, so it is a phase of $\Psi$.  It is cancelled exactly by the similar divergence of the lapse shift. The finite term is imaginary in $\Gamma$, so it is real in $\psi_4$ and enters the correlators. See appendix \ref{sec:taub_nut} for details. In the flat slicing, a homogeneous internal line requires $s=|\mathbf k_a+\mathbf k_b|=0$ exactly. The factor $\delta_{ab}\delta_{cd}$ becomes $\delta^3(\mathbf k_a+\mathbf k_b)\,\delta^3(\mathbf k_c+\mathbf k_d)$, one delta function more than a connected correlator carries. Per unit volume, it is suppressed by $1/V$, and it is discarded together with the $\mathbf k=0$ mode. On $S^3$ the labels are discrete, and the volume is finite, so the singlet in $G^a\otimes G^a$ has unit weight.


\subsection{Origin of the Poles of the coefficients}
\label{sec:poles_of_coefficients}
At the saddles, every tree-level coefficient is a rational function of $w_f$ whose coefficients are rational in the labels. The singularities in the labels are those of the flat-slicing analogue. These poles arise from the endpoint at the south pole. Near the south pole, $w\simeq\tfrac{\ii}{2}H^2N_ct\to0$. There each regular mode behaves as $f_n=\tfrac12w^{l/2}[(l+2)+lw]$, a harmonic polynomial of degree $l$ on the locally flat $\mathbb R^4$ of the cap, and the measure is $N_c\dd t\propto\dd w/(1+w)^2$. An $m$-leg vertex therefore integrates
\begin{equation}
\label{eq:pole_integration}
\int_0^{w_f}\!\dd w\;w^{l_T/2}\,\frac{\prod_r[(l_r+2)+l_rw]}{(1+w)^2}=\sum_{j\ge0}\frac{r_j\,w_f^{\,l_T/2+j+1}}{l_T/2+j+1}+\dots,
\end{equation}
where the $r_j$ are the Taylor coefficients of the last factor. This expansion produces a ladder of candidate simple poles at $l_T=-2,-4,-6,\dots$, where the integral $\int_0t^{\,l_T/2+j}\dd t$ becomes logarithmic at the south pole. The first rung is dimension counting on the flat $\mathbb R^4$ at the pole. The higher rungs come from the curvature of the cap, through the measure $(1+w)^{-2}$ and the subleading term $l\,w$ of each mode, so they are spaced by $2$. The ladder truncates because every two-derivative kernel is a total derivative. An $m$-point contact coefficient has exactly $m-1$ simple poles, at $l_T=-2,\dots,-2(m-1)$, see appendix \ref{sec:npoint}.
\begin{itemize}
\item For $\psi_3$ these are $\Omega=\pm1$, the factors $(\Omega^2-1)$ in $Q_0,Q_1,Q_2$.
\item The quartic contact and kinetic terms, and the exchange, have poles at $l_T=-2,-4,-6$: the factors $p+1,p+2,p+3$ in~\eqref{eq:quartic_time_integral}.
\item In the exchange, the earlier vertex alone can sit near the pole. This gives partial-energy poles at $\Omega_{abe}=n_a+n_b+n_e=\pm1$ and $\Omega_{cde}=\pm1$, the factors $\Omega^2-1$ of $Q_{abe}$ and $Q_{cde}$, which become double when the two vertices are equal.
\end{itemize}
The Lorentzian segment is compact, and its integrand is entire in the labels, so it adds no such poles. The pole set is symmetric under $\Omega\to-\Omega$, the label reflection $n\to-n$ of eq. \ref{eq:name:holo}. No physical coefficient ever sits on a pole: $l_r\ge2$ gives $\Omega\ge9$ at three points. The poles nevertheless fix the analytic form, the flat limit and the bootstrap of the coefficients. They are reached by the continued labels inside the cut, on stretched configurations $l_e=l_a+l_b$, where $\Omega_{ab,-e}=1$. These are the $S^3$ analogue of folded kinematics, and for the no-boundary state they cancel in $\psi_4$. This is the closed-slicing counterpart of the statement that the cutting rules determine $\psi_n$ only together with the absence of folded singularities ~\cite{Albayrak:2023hie}.

\section{Cosmological correlators}
\label{sec:correlator}
So far we have computed the wave function of the universe by performing the path integral over the background ($q$) and the metric field $h_{ij}$. Then we have performed the lapse integration, where we observe that the wave function receives contribution from summing over two saddles in the Lorentzian regime. This follows from the lapse integration contour  $N_c\in(-\infty,+\infty)$, such that the state satisfies the Wheeler-DeWitt equation; see appendix \ref{app:WDW}. Now we proceed to compute the correlators from this wave function, which accounts for the summation over two saddles. This summation will lead to an interference term in the correlators. We also comment on when this term becomes important and when one recovers the usual relations between the wave function coefficients and correlators as in the standard literature. The cosmological correlator is defined as follows

\begin{equation}
\label{eq:correlator}
\langle h_ah_b\cdots h_n\rangle=\frac{\int \mathcal{D}h\,\, h_ah_b\cdots h_n |\Psi(q_f,h)|^2}{\int \mathcal{D}h\,\,  |\Psi(q_f,h)|^2}.
\end{equation}
The correlators as above depend on the finite size of the universe ($q_f$). 
\subsection{The sum over saddles and the Born rule}
\label{sec:born}
To evaluate the correlators, which are physical observables, we consider the wave function in the Lorentzian signature, which corresponds to $H^2 q_f>1$. In this regime, the wave function is the sum over contributions from two antilinear pairs of saddles $N_\pm$; $\Psi=\Psi_++\Psi_-$; where $\Psi_\pm$ is computed on the saddles $N_\pm$. Define the following expectation values, which are computed w.r.to individual saddles
\begin{equation}
\label{eq:define_exp_value}
\langle O\rangle_+=\frac{\langle\Psi_+|\hat O|\Psi_+\rangle}{\langle\Psi_+|\Psi_+\rangle},\qquad
\mathcal{X}=\frac{\langle\Psi_+|\Psi_-\rangle}{\langle\Psi_+|\Psi_+\rangle},\qquad
\langle O\rangle_\times=\frac{\langle\Psi_+|\hat O|\Psi_-\rangle}{\langle\Psi_+|\Psi_-\rangle}.
\end{equation}
The exact expectation value of product of fields $(O)$ computed in state $\Psi$ is given by
\begin{equation}
\label{eq:Ofull}
\langle O\rangle_\Psi=\frac{\langle O\rangle_++\mathrm{Re}[\mathcal{X}\langle O\rangle_\times]}{1+\mathrm{Re}\,\mathcal{X}}.
\end{equation}
Since $|\Psi_+|=|\Psi_-|$ (at real $G_N$ or, $\theta=0$; see Sec. \ref{sec: regulator_optical_break}), the expectation value computed in any of the no-boundary saddles is the same: $\langle O\rangle_+=\langle O\rangle_-$.

\paragraph{The branch probability distribution.} For real boundary data antilinearity gives $\Psi_-=\Psi_+^*$, so the Born weight splits as $|\Psi|^2=2|\Psi_+|^2+2\re(\Psi_+^{\,2})$. The first term is common to the two saddles. The second is their interference, whose integrated weight relative to the first is $\re\mathcal X$ in~\eqref{eq:Ofull}. Up to this term, the distribution of the final-slice gravitons is governed by the common modulus,
\begin{equation}\label{eq:P}
\mathcal P[h_f]\propto|\Psi_+[h_f]|^2=\exp\Big[-\frac12W_{ab}h_ah_b-\frac1{3!}W_{abc}h_ah_bh_c-\frac1{4!}W_{abcd}h_ah_bh_ch_d-\dots\Big],
\end{equation}
with kernels $W_n=2\re\tilde\psi_n(N_+)=2\re\tilde\psi_n(N_-)$. The imaginary parts of the coefficients, which carry all the local late-time divergences are branch phases and drop out, so the kernels are finite at late times and independent of local counterterms. Expanding~\eqref{eq:P} around the Gaussian gives the standard tree-level relations ~\cite{Maldacena:2002vr,Bonifacio:2022vwa}
\begin{gather}
\langle h_ah_b\rangle=\delta_{ab}P_a,\qquad \langle h_ah_bh_c\rangle=-W_{abc}\,P_aP_bP_c,\label{eq:corr23}\\
\langle h_ah_bh_ch_d\rangle_c=P_aP_bP_cP_d\Big[-W_{abcd}+\sum_eP_e\big(W_{abe}W_{cde}+W_{ace}W_{bde}+W_{ade}W_{bce}\big)\Big],\label{eq:corr4}
\end{gather}
with $P_a=1/W_{aa}$, so that a connected $m$-point correlator scales as $(G\hbar H^2)^{m-1}$. On the sphere they hold at any final slice, and the sums over $e$ are finite by the $SU(2)\times SU(2)$ selection rules.

\paragraph{Power spectrum and bispectrum at finite size.} The two- and three-point correlators take the closed forms
\begin{equation}\label{eq:P-finite-qf}
\langle h_n h_n\rangle_{q_f}=\frac{2\hbar H^2}{M_{\rm Pl}^2}\,
\frac{1+\lambda_n/(H^2q_f)}{n\lambda_n},
\end{equation}
\begin{equation}
\label{eq:bisp-finite-qf}
\begin{split}
&\langle h_{a}h_{b}h_{c}\rangle_{q_f}
=\frac{4\hbar^2H^4}{M_{\rm Pl}^4}\,
\frac{C_{abc}}{\prod_{r}n_r\lambda_{n_r}}
\Big[-2F_{S^3}+\frac{A_1}{H^2q_f}+\frac{A_2}{(H^2q_f)^2}\Big],\\
\text{where}\quad&F_{S^3}=\frac{\sigma_3+\Omega\sigma_2-\Omega^3+3\Omega}{\Omega^2-1},\qquad
A_2=\frac{2\Omega\prod_r\lambda_{n_r}}{\Omega^2-1},\\
&A_1=\frac{2\big(-2\Omega^2\sigma_3+3\sigma_3-2\Omega^3+3\Omega\sigma_2
+\sigma_2\sigma_3+\Omega\sigma_2^2+4\Omega\big)}{\Omega^2-1}.
\end{split}
\end{equation}
The power spectrum approaches the global Bunch--Davies value $2\hbar H^2/(M_{\rm Pl}^2n\lambda_n)$ at late times. The size dependence of the bispectrum is an \emph{exact} quadratic polynomial in $1/(H^2q_f)$: the curvature of the $S^3$ produces no further corrections. Since $F_{S^3}<0$, the sign of the bispectrum is that of $C_{abc}$, and in the large-radius limit; see eq. \eqref{eq:MP} it reduces to the Maldacena--Pimentel bispectrum \cite{Maldacena:2011nz}.

\paragraph{The four-point correlator.} The trispectrum~\eqref{eq:corr4} has two parts. The kernel $W_{abcd}=2\re\tilde\psi_4$ contains the bulk physics: the spatial, kinetic and constraint contact terms, the bulk graviton exchange and the homogeneous terms. The second term glues two cubic kernels on the final slice. Every piece of $W_{abcd}$ is finite at late times: the $1/\delta$ term of the spatial contact vertex sits in $\operatorname{Im}\psi_4$, the bulk exchange tends to a real rational number, and the divergences of the scale-factor exchange and the lapse shift cancel. In the large-radius limit the local and exchange parts reproduce the de~Sitter graviton trispectrum~\cite{Bonifacio:2022vwa}, with relative corrections $O(R^{-2})$.

The homogeneous terms have no flat-slicing counterpart. Their label structure $\delta_{ab}\delta_{cd}$ means that they contribute only to $\langle h_ah_ah_ch_c\rangle_c$, the correlation between the variances of two different modes: the graviton energy backreacts on the global lapse and scale factor and, through them, on the width of every other mode. In flat slicing this effect carries zero momentum and is volume suppressed; on $S^3$ it enters at the same order in $G$ as graviton exchange. The exact homogeneous $l=2$ sector makes this concrete (see appendix Sec.~\ref{sec:taub_nut}). 

\paragraph{When is a single branch enough?} The interference is controlled by the overlap $\mathcal X$. To leading order each branch is Gaussian in every mode, $\Psi_\pm\propto e^{-\frac12\psi_2(N_\pm)h^2}$, so $\mathcal X=\prod_a\mathcal X_{n_a}$ with $\mathcal X_n=(\re\psi_2/\psi_2^*)^{1/2}$ and $|\mathcal X_n|=(\cos\arg\psi_2)^{1/2}=(1+x_f^2/n^2)^{-1/4}$. On the sphere of radius $a_f$, a level-$n$ harmonic has physical wavelength $\sim a_f/n$, so it lies outside the Hubble radius $1/H$, the radius of the static-patch horizon, when $n\lesssim Ha_f=\sqrt{1+x_f^2}=1/\cos\vartheta_f$. At the throat, no TT level is outside; as $x_f$ grows, the levels $n=3,4,\dots$ exit in turn, and the number of superhorizon states, $\sum_{n\le x_f}g_n\simeq\tfrac23x_f^3$ with $g_n=2(n^2-4)$, grows like the number of Hubble volumes in the sphere. For these modes $\arg\psi_2=\pm\arctan(x_f/n)$ is large and opposite on the two saddles. Keeping only them,
\begin{equation}\label{eq:overlap-bound}
|\mathcal X|\le\exp\Big[-\frac14\sum_{3\le n\le x_f}g_n\ln\Big(1+\frac{x_f^2}{n^2}\Big)\Big]\simeq e^{-c\,x_f^3},\qquad c\simeq0.187>0,
\end{equation}
the last form for large $x_f$. The inequality holds because every factor $|\mathcal X_n|\le1$: modes inside the horizon have $\psi_2$ nearly real and can only reduce $|\mathcal X|$ further. Already at $x_f=5$, where only the levels $n=3,4,5$ have left the horizon, $|\mathcal X|<10^{-7}$. The bound depends only on the phase of $\psi_2$, not on $G\hbar H^2$, and non-Gaussian terms correct $\ln|\mathcal X|$ only at relative order $G\hbar H^2$. The branches therefore decohere once a few tensor levels have left the horizon, and a single branch describes all T-even correlators ~\eqref{eq:corr23}--\eqref{eq:corr4} up to $O(|\mathcal X|)$ \cite{Hartle:2008ng, Halliwell:1989vw}. 

The full sum is needed in two situations. Near the
Euclidean--Lorentzian transition, $x_f\lesssim (G\hbar H^2)^{1/3}$, the branches
have not separated, and the uniform (Airy) form of $\Psi$ replaces the
per-branch expansion. T-odd observables are sensitive to ${\rm Im}\,\psi_n$ and
satisfy $\langle O\rangle_-=-\langle O\rangle_+$, so they cancel in the real
wave function; an example is the squeezing correlation
$\langle\tfrac12\{h,\pi_h\}\rangle_\pm=\mp\hbar x_f/2n$.


\section{Conclusions and outlook}
\label{sec:conclusions}
In this paper, we have studied the tree-level wave function coefficients and the cosmological correlators for gravitons on the complex no-boundary saddles in Einstein gravity with the spatial slice given by finite $S^3$ global slicing. The wave function of the universe is defined as the path integral over the background metric and the fluctuation field together with the lapse integration over real line. Such a state satisfies the Wheeler-DeWitt equation. The Bunch-Davies condition is imposed via the momentum condition on the path integral, which imposes regularity at the south pole of the complex saddle. The purpose of this work is to apply the framework of the cosmological correlators directly at the complex saddles that dominate the path integral. The tree expansion organizes into a set of Feynman rules on a complex contour. Utilizing the antilinearity, hermitian analyticity and south pole regularity of the complex saddles, we derive the standard optical relations among the tree-level wave function coefficients. The contribution of the saddles to the path integral in the Picard-Lefschetz method requires breaking the antilinearity via the complex rotation of the Newton constant. Such a complex regulator is seen to affect the optical relations. We have finally computed the correlators exactly for a finite-size universe with curvature correction, accounting for the sum over two saddles and recovering the standard result once a few tensor levels have left the horizon.

We start by expanding the action up to quartic order in metric fluctuation. The exponential parametrization of fluctuation simplifies the vertex structure: it has no pure-tensor vertex due to the cosmological constant, a single coupling between the scale factor and the gravitons, and no cubic time-derivative vertex. Solving the second-order constraints showed that, on $S^3$, the lapse is sourced by the energy density via a curvature-dependent operator. The $l=1$ solvability conditions are the linearization-stability charges of the de~Sitter isometries, and they vanish at the no-boundary saddles, so the constraint sector is consistent and enters only at the quartic order. The tree expansion of the on-shell action organizes into various Feynman diagrams with Vertices and Propagators along the complex time contour. These are summarized in table \ref{tab:convertices}. Choosing the Neumann boundary condition, the path integral is dominated by a pair of no-boundary saddles. The initial momentum condition acts as an $i\epsilon$ prescription which ensures the regularity at the south pole of the Euclidean cap. Hence, in our set-up, the $i\ep$ prescription is the output of the path integral rather than imposed by hand.

The second lesson concerns the unitarity at the complex saddle. The imaginary initial momentum sets each saddle on a regular Euclidean cap, preparing the state at the throat for unitary Lorentzian evolution. The evolution operator at the complex lapse splits into a euclidean preparation times Lorentzian evolution; see eq. (\ref{eq:evo_oper_complex_sadd}). The time evolution at the complex saddle is represented by a time contour. Under the conjugation operation the euclidean cap changes and the contour is mapped to the conjugate contour.
Time-reversal invariance of the no-boundary state gives the antilinearity and the reality of the wave function. Antilinearity relates the two saddles but constrains neither; the missing ingredient is the holomorphic reflection, which uses the conjugate no-boundary contour and holds only at the saddles. Together with the cut identity, we derive the contact and exchange relations of the cosmological optical theorem, eqs ~\eqref{eq:name:disc} and~\eqref{eq:cotx:COT}, saddle by saddle without any $\ii\epsilon$. The theorem thus rests on weaker premises than in flat slicing: Hermiticity, the reality of the no-boundary state and south-pole regularity.

Then we proceed to perform the lapse integral over the real contour. Integrating over the lapse shifts its saddle and adds a new term to the four-point coefficient. In the Euclidean regime antilinearity places the saddles on a Stokes ray, and selecting the relevant one requires breaking it, commonly by rotating Newton's constant ($G_N=|G_N|e^{i\theta}$). This multiplies every tree coefficient by a common phase. The complex regulator violates the optical theorem by the definite amount. This is a gravitational analogue of the non-hermitian coupling, which is known to break optical relations. Normalizability of every graviton mode on both saddles, then bounds the rotation which closes at late time. 

We then evaluated the tree level coefficients through the quartic orders at the Hartle--Hawking saddles. We evaluate all the vertex time integrals for finite size and curvature. The two-point coefficient, reproduces the width of the global Euclidean vacuum. The three-point coefficient has only the contact diagram and is the exact finite-curvature extension of the Maldacena--Pimentel bispectrum. At quartic order there are both contact and exchange diagrams. The second order constraint starts effecting at this order. All the vertex time integrals ,in the flat slicing limit, reproduce the known results and trispectrum. Every tree-level coefficient is found to be rational in $\ee^{2\ii\vartheta_f}$, where $\vartheta_f$ is the conformal time of the final slice measured from the throat, with no late-time logarithm. The only divergences are the local phases. These coefficients have poles and they arise form the south pole of the euclidean cap giving the geometric origin of the poles. These are simple poles at negative integer angular momenta, which merge into the flat total-energy pole at large radius. Integrating over the background also produces something no fixed-background computation contains: a homogeneous channel in the trispectrum. The lapse-saddle shift and the scale-factor exchange contribute for pairwise-equal labels at the same order as graviton exchange. In flat slicing this channel has zero momentum and is volume suppressed, but on $S^3$ it is required by the Wheeler--DeWitt equation.

Finally, we compute the cosmological correlators follow utilizing the Born rule from the wave function accounting the sum over two relevant saddles. Their equal moduli make the distribution depend only on the common real parts, and the standard relations between correlators and coefficients are recovered at finite size, with the exact power spectrum and bispectrum. The branch overlap factorizes over modes and decays rapidly once a few tensor levels have left the horizon, so a single branch describes all T-even observables. The integrated background, meanwhile, adds genuinely new homogeneous terms to the trispectrum for pairwise equal labels, i.e., $\langle h_ah_ah_ch_c\rangle_c$.

There are several future directions. The most immediate is the one-loop extension, where the quantum shift of the lapse saddle and the second lapse derivative of the two-point coefficient must be included alongside the graviton, ghost and scale-factor loops.  A second is the explicit evaluation of the angular couplings for arbitrary harmonics, which would complete the trispectrum and weigh the homogeneous channel against graviton exchange. A third is to test the coefficients against the Kontsevich--Segal allowability criterion beyond the Gaussian level, and to ask whether the bound is an instance of it. Natural extensions include Robin and fixed-extrinsic-curvature boundary conditions, different wormhole-like initial conditions \cite{Betzios:2024oli, Betzios:2026ezn}, slow-roll inflation, and a bootstrap of the closed-slicing coefficients from their poles.


\begin{acknowledgments}

We gratefully acknowledge the organizers of the workshop ``Advances in Black Hole Theory,'' held at IISER Pune, where some of the discussions that contributed to this work took place. We have used Claude Opus 5.5 and ChatGPT for literature survey, computation and language editing. All results and equations have been independently verified by the authors, who take full responsibility for any errors. We appreciate the ongoing “Gauge-Gravity by Ghats” seminar series which guided us in addressing some issues during the course of this work. G.N. also acknowledges the startup support from IISc leading to workstation purchase where some of the simulations
have been performed.

\end{acknowledgments}

\appendix

\section{Quartic expansion of the action}
\label{app:quartic}
We sketch how~\eqref{eq:Squartic}--\eqref{eq:P4} and~\eqref{eq:Lc}--\eqref{eq:jl} follow from the ansatz~\eqref{eq:metric_ansatz}. We collect the identities needed for the tensor vertices and constraint
sources in the main text. Set $\widehat\gamma=\rho e^h$,
$\Omega=\widehat\gamma^{-1}\dot{\widehat\gamma}$ and
$\sigma^i{}_j=\tfrac12\widehat\gamma^{ik}
(\widehat\nabla_k N_j+\widehat\nabla_j N_k)$, where
$N_i=\widehat\gamma_{ij}N^j$. Indices on $h$ and its powers are moved
with $\rho$. Since $\operatorname{tr}h=0$, the volume element is fixed
and $\widehat\nabla_iN^i=\bar D_iN^i\equiv d$. The ADM bulk action is
\begin{align}
 S_{\rm ADM}=\frac{M_{\rm Pl}^2}{2}\int dt\,d^3x\sqrt\rho\,
 \biggl\{&N_c(1+\alpha)(\widehat R-2\Lambda q)\nonumber\\
 &+\frac{q^2}{N_c(1+\alpha)}
 \left[-\frac{3\dot q^2}{2q^2}+\frac14\operatorname{tr}\Omega^2
 +\frac{2\dot q}{q}d-\operatorname{tr}(\Omega\sigma)
 +\operatorname{tr}\sigma^2-d^2\right]\biggr\}.
 \label{eq:A_ADM}
\end{align}
The boundary terms are those specified in the main text; at zero
lapse and shift perturbations, the extrinsic-curvature trace is
independent of $h$.

\textit{Kinetic term.}
The exponential parametrization gives
\begin{equation}
 \Omega=\dot h-\frac12[h,\dot h]
 +\frac16[h,[h,\dot h]]+\cdots,
 \qquad
 \operatorname{tr}\Omega^2
 =\operatorname{tr}\dot h^2-\frac1{12}\operatorname{tr}[h,\dot h]^2
 +O(h^6).
 \label{eq:A_kinetic}
\end{equation}
Cyclicity removes the cubic term; the quartic density is
$-q^2\operatorname{tr}[h,\dot h]^2/(48N_c)$.

\textit{Spatial curvature.}
Let $C^k{}_{ij}=\widehat\Gamma^k{}_{ij}-\bar\Gamma^k{}_{ij}$.
The fixed determinant implies $C^k{}_{ki}=0$, and hence
\begin{equation}
 \widehat R_{ij}=2\rho_{ij}+\bar D_k C^k{}_{ij}
 -C^k{}_{j\ell}C^\ell{}_{ik}.
 \label{eq:A_Ricci}
\end{equation}
Contracting with $\widehat\gamma^{ij}$ and integrating by parts gives
\begin{equation}
 \int_{S^3}\sqrt\rho\,\widehat R
 =\int_{S^3}\sqrt\rho\,
 \left[2\operatorname{tr}e^{-h}
 +\widehat\gamma^{ij}C^k{}_{i\ell}C^\ell{}_{jk}\right],
 \qquad C=\frac12e^{-h}Q(e^h).
 \label{eq:A_curvature_identity}
\end{equation}
Here $Q(X)^k{}_{ij}=\bar D_iX^k{}_j+\bar D_jX^k{}_i-\bar D^kX_{ij}$.
Only $C=C_1+C_2+C_3+O(h^4)$ is needed:
\begin{equation}
 C_1=\frac12Q(h),\quad
 C_2=\frac14Q(h^2)-\frac12hQ(h),\quad
 C_3=\frac1{12}Q(h^3)-\frac14hQ(h^2)+\frac14h^2Q(h).
 \label{eq:A_connections}
\end{equation}
Matrix multiplication acts on the upper index. In particular, the
unreduced quartic curvature density is
\begin{equation}
 \mathcal V_4=\frac1{12}\operatorname{tr}h^4
 +\frac12(h^2)^{ij}(C_1C_1)_{ij}
 -2h^{ij}(C_1C_2)_{ij}+C_2C_2+2C_1C_3,
 \label{eq:A_raw_quartic}
\end{equation}
where $(C_rC_s)_{ij}=(C_r)^k{}_{i\ell}(C_s)^\ell{}_{jk}$ and
$C_rC_s=\rho^{ij}(C_rC_s)_{ij}$.
Using TT conditions, integration by parts on $S^3$,
$\bar D_i\bar D_jh^{ik}=3h_j{}^k$, and
$\operatorname{tr}h^4=\tfrac12(\operatorname{tr}h^2)^2$, the expansion
$\widehat R\simeq6+\mathcal V_2+\mathcal V_3+\mathcal V_4$ reduces to
\begin{align}
 \mathcal V_2&\simeq-\frac14\bar D_kh_{ij}\bar D^kh^{ij}
 -\frac12h_{ij}h^{ij},\nonumber\\
 \mathcal V_3&\simeq\frac14h^{ij}\bar D_jh_{km}
 (\bar D_ih^{km}-2\bar D^mh_i{}^k)
 -\frac13\operatorname{tr}h^3,\nonumber\\
 \mathcal V_4&\simeq P_4+\frac1{24}(h_{ij}h^{ij})^2.
 \label{eq:A_reduced_curvature}
\end{align}
Here $\simeq$ denotes equality under the spatial integral, and
$P_4$ is the seven-contraction expression in the main text.
Its specified derivative basis must be retained: commuting covariant
derivatives can move curvature terms between the two quartic pieces.

\textbf{Constraint sector:}
Linear tensor sources vanish by the TT conditions, so the
sourced lapse and shift start at $O(h^2)$. Their quartic
contribution therefore requires only background quadratic
terms and linear couplings to two tensors. Use
$N^i=(N_c/\bar q)\widehat N^i$ and
$\widehat N^i=\bar D^i\widehat\psi+\widehat\beta^i$,
with $\bar D_i\widehat\beta^i=0$.
The homogeneous lapse is included in $N_c$, so
$\int\sqrt\rho\,\alpha=0$; background terms linear in
the shift integrate to zero.

Expanding $(1+\alpha)^{-1}=1-\alpha+\alpha^2+\cdots$
in the ADM kinetic term gives the lapse source
$N_c\alpha\widehat\jmath_\alpha$:
\begin{equation}
 \widehat\jmath_\alpha
 =\widehat R^{(2)}
 -\frac{\bar q^2}{4N_c^2}\dot h_{ij}\dot h^{ij},
 \qquad
 \widehat R^{(2)}
 =-\frac14\bar D_kh_{ij}\bar D^kh^{ij}
  -\frac12h_{ij}h^{ij}.
 \label{eq:A_lapse_source}
\end{equation}
The curvature contribution comes from
$N_c\alpha\widehat R$.
To obtain it pointwise, use $C_1=\tfrac12Q(h)$ and
$C_2=\tfrac14Q(h^2)-\tfrac12hQ(h)$ in
\begin{equation}
 \widehat R^{(2)}
 =h_{ij}h^{ij}
 +\rho^{ij}\bar D_k(C_2)^k{}_{ij}
 -h^{ij}\bar D_k(C_1)^k{}_{ij}
 -\rho^{ij}(C_1)^k{}_{j\ell}(C_1)^\ell{}_{ik}.
 \label{eq:A_pointwise_R2}
\end{equation}
TT conditions reduce this to
\eqref{eq:A_lapse_source} without dropping spatial
divergences, which cannot be discarded when multiplied
by $\alpha$.

For the shift, integration by parts of
$-\bar q^2\Omega^j{}_i\widehat\nabla_jN^i/N_c$
gives $N_c\widehat N^i\widehat\jmath_i$, with
\begin{align}
 (\widehat\nabla_j\Omega^j{}_i)_{(2)}
 &=-\frac12\bar D_j[h,\dot h]^j{}_i
   -(C_1)^k{}_{ji}\dot h^j{}_k,
 &
 (C_1)^k{}_{ji}\dot h^j{}_k
 &=\frac12\dot h^{jk}\bar D_i h_{jk},
 \nonumber\\
 \widehat\jmath_i
 &=\frac{\bar q}{N_c}
   (\widehat\nabla_j\Omega^j{}_i)_{(2)}
 =-\frac{\bar q}{2N_c}
 \left(
 \bar D_j[h,\dot h]^j{}_i
 +\dot h^{jk}\bar D_ih_{jk}
 \right).
 \label{eq:A_shift_source}
\end{align}
The background kinetic term supplies
$-3\dot{\bar q}^{\,2}\alpha^2/(2N_c)$, while the
trace--shift term supplies
$-2\dot{\bar q}\alpha\bar D^2\widehat\psi$.
Writing $\Delta=\bar D^2$, integration by parts with
$\bar R_{ij}=2\rho_{ij}$ gives
\begin{equation}
 \int\sqrt\rho\,
 \left[
 \bar D_{(i}\widehat N_{j)}
 \bar D^{(i}\widehat N^{j)}
 -(\bar D_i\widehat N^i)^2
 \right]
 =
 \int\sqrt\rho\,
 \left[
 2\widehat\psi\Delta\widehat\psi
 -\tfrac12\widehat\beta^i
  (\Delta+2)\widehat\beta_i
 \right].
 \label{eq:A_shift_square}
\end{equation}
Combining these terms gives
\begin{align}
 S_c
 =\frac{M_{\rm Pl}^2}{2}
 \int dt\,d^3x\sqrt\rho\,
 \biggl[
 &-\frac{3\dot{\bar q}^{\,2}}{2N_c}\alpha^2
 -2\dot{\bar q}\alpha\Delta\widehat\psi
 \nonumber\\
 &+N_c\left(
 2\widehat\psi\Delta\widehat\psi
 -\tfrac12\widehat\beta^i(\Delta+2)\widehat\beta_i
 +\alpha\widehat\jmath_\alpha
 -\widehat\psi Y
 +\widehat\beta^i\widehat\jmath_i^T
 \right)
 \biggr],
 \label{eq:A_constraint_action}
\end{align}
where $Y=\bar D^i\widehat\jmath_i$ and
$\widehat\jmath_i^T$ is its transverse part.
Varying the three auxiliary fields yields
\begin{equation}
 \frac{3\dot{\bar q}^{\,2}}{N_c}\alpha
 +2\dot{\bar q}\Delta\widehat\psi
 =N_c\widehat\jmath_\alpha,
 \quad
 -2\dot{\bar q}\Delta\alpha
 +4N_c\Delta\widehat\psi=N_cY,
 \quad
 (\Delta+2)\widehat\beta_i=\widehat\jmath_i^T.
 \label{eq:A_constraint_equations}
\end{equation}
Since $S_c$ is quadratic plus linear in these fields,
stationarity sets twice its quadratic part plus its
linear part to zero. Hence
\begin{equation}
 \delta S_4=S_c\big|_{\rm sol}
 =
 \frac{M_{\rm Pl}^2}{4}
 \int dt\,d^3x\sqrt\rho\,N_c
 \left(
 \alpha\widehat\jmath_\alpha
 -\widehat\psi Y
 +\widehat\beta^i\widehat\jmath_i^T
 \right)_{\rm sol}.
 \label{eq:A_constraint_onshell}
\end{equation}
Harmonic projections are understood in
\eqref{eq:A_constraint_equations}.
Solving on the invertible harmonic sectors reproduces
the quartic constraint term~\eqref{eq:dS4sq} of the main text.
The homogeneous background and exceptional harmonic
sectors require their separate constraint treatment.

The projector $P_{\ge2}$ removes $l=0$, the lapse and $Q$ sector. The $l=1$ sector needs
separate treatment. For vectors the kernel of $(\bar D^2+2)$ is spanned by the Killing
vectors, which are pure gauge. For scalars, with $u\equiv\hat\psi-s\alpha$ the $l=1$
block of $S_c$ is $\mathcal L=N_c\,[-6u^2+\alpha(J-sY)-uY]$; only the boost direction
$(1,s)$ is a zero mode. Stationarity in $u$ gives $u=-Y/12$, which adds
$\delta S_4^{L=1}=\frac{M_{\rm Pl}^2}{48}\int dt\,N_c\sum_m Y_m^2$, nonzero only for
$|l_a-l_b|=1$; the $\alpha$ equation is the solvability condition below.

\paragraph{Zero modes and solvability.} With the sources switched off, the constraint equations~\eqref{eq:A_constraint_equations} have the $l=1$ zero modes
\begin{equation}\label{eq:D5}
(\alpha,\hat\psi,\hat\beta)=\big(S^{(m)},\,s\,S^{(m)},\,0\big),\qquad
(\alpha,\hat\psi,\hat\beta)=\big(0,\,0,\,\xi^{(r)}\big),\qquad s\equiv\frac{\dot{\bar q}}{2N_c},
\end{equation}
where $S^{(m)}$, $m=1,\dots,4$, are the $l=1$ scalar harmonics, $\bar D^2S^{(m)}=-3S^{(m)}$,
and $\xi^{(r)}$, $r=1,\dots,6$, the Killing vectors of $S^3$. These are the lapse and shift of
the four boosts and six rotations of de Sitter space; at the saddle $s=H^2N_\pm t+i$, and the
ratio of shift to lapse is that of a boost. Contracting~\eqref{eq:A_constraint_equations} with~\eqref{eq:D5}, the
homogeneous terms cancel, and the solution~\eqref{eq:alpha2} exists only if
\begin{equation}\label{eq:D6}
Q^{(m)}\equiv\int\!\sqrt\rho\;\big(S^{(m)}J+s\,\bar D^iS^{(m)}\,\hat\jmath_i\big)
=\frac{1}{2N_c}\int\!\sqrt\rho\;S^{(m)}\mathcal Z=0,\qquad
Q^{(r)}\equiv\int\!\sqrt\rho\;\xi^{(r)i}\,\hat\jmath_i=0 .
\end{equation}
These are the linearization-stability charges of the gravitons \cite{Moncrief:1975,Higuchi:1991tk,Higuchi:1991tm}.

\paragraph{Vanishing at the saddles.} Evaluated on solutions of~\eqref{eq:modeeq}, the charges
(\ref{eq:D6}) are bilinear in the modes and independent of $t$: this is the Noether identity
of the isometry generated by (\ref{eq:D5}), and it holds holomorphically along the complex
contour. At $N_\pm$ the slice closes, $\bar q(0)=0$, with $s(0)=i$, and the regular modes obey
$K_a=O(t^{l_a/2})$ by~\eqref{eq:KHH}. Every term in $J$, $Y$ and $\hat\jmath$ built from $K_a,K_b$ is then
$O(t^{(l_a+l_b)/2})$, so each charge vanishes at $t=0$ and hence for all $t$, pair by pair in
the harmonics. Equivalently, the regular solutions span the de Sitter-invariant subspace of
the Euclidean vacuum, on which the charges vanish. This is the classical counterpart of the
statement that the no-boundary state satisfies the de Sitter Gauss law \cite{Higuchi:1991tk}.


\section{The Wheeler-DeWitt equation}
\label{app:WDW}
In this appendix, we show that the wave function, as defined in eq. (\ref{eq:Psi}) satisfies the Wheeler-DeWitt equation in each order of fluctuation, at the tree level. With the constraints imposed, $\Psi=\int_{\mathcal C}\dd N_c\,\langle q_f,h_f|\ee^{-\ii N_c\hat{\mathcal H}/\hbar}|{\rm NB}\rangle$. Acting with $\hat{\mathcal H}$ gives a total derivative in $N_c$:
\begin{equation}
\hat{\mathcal H}\Psi=\int_{\mathcal C}\dd N_c\;\ii\hbar\,\partial_{N_c}\langle q_f,h_f|\ee^{-\ii N_c\hat{\mathcal H}/\hbar}|{\rm NB}\rangle=\ii\hbar\Big[\langle q_f,h_f|\ee^{-\ii N_c\hat{\mathcal H}/\hbar}|{\rm NB}\rangle\Big]_{\rm ends\ of\ \mathcal C}=0.
\end{equation}
On the real line both ends vanish, because the integrand is Gaussian-damped: for large real $N_c$, $\im S_0(N_c)\to6\kappa H^2N_c^2$, see~\eqref{eq:S0def}. Hence $\hat{\mathcal H}\Psi=0$.

At each saddle $\Psi\simeq\ee^{\ii\mathcal A/\hbar}$, where $\mathcal A(q_f,h_f)$ is the on-shell action at the lapse saddle. To leading order in $\hbar$, $\hat{\mathcal H}\Psi=0$ becomes the Hamilton--Jacobi equation: the classical constraint with the momenta replaced by derivatives of $\mathcal A$,
\begin{equation}\label{eq:HJsimple}
\underbrace{-\frac{\pi_q^2}{6\kappa}-6\kappa(1-H^2q_f)}_{\rm background}
+\underbrace{\sum_a\Big[\frac{2\,\pi_a^2}{\Mp^2q_f^2}+\frac{\Mp^2\lambda_a}{8}h_a^2\Big]}_{\rm free\ gravitons}
\underbrace{-\frac{\Mp^2}{12}C_{abc}h_ah_bh_c+\mathcal H_4+\dots}_{\rm interactions}=0,
\end{equation}
with $\pi_q=\partial\mathcal A/\partial q_f$ and $\pi_a=\partial\mathcal A/\partial h_a$. Here $\pi_q$ is the canonical momentum, $-3\kappa\dot q/N_c$, which is $2\kappa$ times the normalization of~\eqref{eq:neuman_condition}.
The first two groups follow from the quadratic actions~\eqref{eq:S0def} and~\eqref{eq:S2modes}. We insert
\begin{equation}
\mathcal A=S_0(q_f)+\frac12\Gamma_{2,a}h_a^2+\frac1{3!}\Gamma_{3,abc}h_ah_bh_c+\frac1{4!}\Gamma_{4,abcd}h_ah_bh_ch_d+\dots
\end{equation}
and require~\eqref{eq:HJsimple} to hold at each power of $h$. Two short-hands are useful: the background momentum $\partial_{q_f}S_0=-6\kappa x_f$ (at $N_+$), and the \emph{width rate} of mode $a$,
\begin{equation}
\omega_a\equiv\frac{2\,\Gamma_{2,a}}{\Mp^2q_f^2}=\frac{\ii\lambda_a}{2q_f\,(n_a-\ii x_f)} .
\end{equation}
With these, the background term generates $2x_f\,\partial_{q_f}$ acting on the $h$-dependent part of $\mathcal A$, and the free-graviton term generates the factors $\omega_a$.

\paragraph{Order $h^0$: the background.} Only the first group contributes:
\begin{equation}
-\frac{(6\kappa x_f)^2}{6\kappa}-6\kappa\,(1-H^2q_f)=-6\kappa x_f^2+6\kappa x_f^2=0,\qquad x_f^2=H^2q_f-1 .
\end{equation}

\paragraph{Order $h^2$: the power spectrum.} Collecting $h_a^2$:
\begin{equation}\label{eq:WDW2}
x_f\,\partial_{q_f}\Gamma_{2,a}+\omega_a\Gamma_{2,a}+\frac{\Mp^2\lambda_a}{8}=0 .
\end{equation}
This is a Riccati equation for the Gaussian width. To check it, insert~\eqref{eq:Gamma2HH}, $\Gamma_{2,a}=\frac{\ii\Mp^2}{4}\frac{q_f\lambda_a}{D}$ with $D=n_a-\ii x_f$, and use $\partial_{q_f}x_f=H^2/(2x_f)$.

\paragraph{Order $h^3$: the bispectrum.} Collecting $h_ah_bh_c$ and writing $\Gamma_{3,abc}=\frac{\Mp^2}{2}C_{abc}I_{abc}$:
\begin{equation}\label{eq:WDW3}
x_f\,\partial_{q_f}I_{abc}+\big(\omega_a+\omega_b+\omega_c\big)\,I_{abc}=\frac12.
\end{equation}
This is a linear first-order equation in $q_f$. The source $\frac12$ is the cubic vertex, and $\omega_a+\omega_b+\omega_c$ accounts for the change of the three Gaussian widths. The closed form~\eqref{eq:I3HH} satisfies it identically.

\paragraph{Order $h^4$: the trispectrum.} The same structure appears, now with three sources:
\begin{equation}\label{eq:WDW4}
\begin{aligned}
x_f\,\partial_{q_f}\Gamma_{4,abcd}+\big(\omega_a+\omega_b+\omega_c+\omega_d\big)\Gamma_{4,abcd}
={}&\mathcal V_{abcd}-\frac{2}{\Mp^2q_f^2}\sum_e\big[\Gamma_{3,abe}\Gamma_{3,cde}+2\ {\rm perms}\big]\\
&+\frac1{6\kappa}\big[\delta_{ab}\delta_{cd}\,\partial_{q_f}\Gamma_{2,a}\,\partial_{q_f}\Gamma_{2,c}+2\ {\rm perms}\big].
\end{aligned}
\end{equation}
Each source on the right corresponds to one class of diagram:
\begin{itemize}
\item $\mathcal V_{abcd}=-12\,\mathcal H_{abcd}$, where $\mathcal H_4=\sum_{abcd}\mathcal H_{abcd}h_ah_bh_ch_d$ at $\pi_a=\Gamma_{2,a}h_a$, is the quartic vertex. It gives the \emph{contact} terms: spatial, kinetic and constraint.
\item $\sum_e\Gamma_3\Gamma_3$ comes from $\pi_a^2$ with $\pi_a\supset\frac12\Gamma_{3,abc}h_bh_c$, and gives the graviton \emph{exchange}~\eqref{eq:Iexch_phi}.
\item $\partial_q\Gamma_2\,\partial_q\Gamma_2$ comes from $\pi_q^2$ with $\pi_q\supset\frac12\partial_{q_f}\Gamma_{2,a}h_a^2$. It has the label structure $\delta_{ab}\delta_{cd}$ and gives the \emph{homogeneous} terms: the lapse shift~\eqref{eq:lapse} and the scale-factor exchange~\eqref{eq:GammaQ}.
\end{itemize}
Without the homogeneous terms, the last source is left unbalanced, so a fixed-lapse $\Gamma_4$ violates the Wheeler-DeWitt equation at quartic order. This is the constraint-level reason for \cref{sec:homog}, consistent with the Taub-NUT check of \cref{sec:taub_nut}.

\paragraph{The pattern.} At every order the Wheeler--DeWitt equation is a first-order flow in $q_f$, with $q_f$ playing the role of time:
\begin{equation}
x_f\,\partial_{q_f}\Gamma_{n}+\Big(\sum_{r=1}^n\omega_r\Big)\Gamma_n=\big(\text{$n$-point vertex}\big)+\big(\text{products of lower }\Gamma\text{'s}\big).
\end{equation}
Since $x_f\partial_{q_f}=\tfrac{H^2}{2}\partial_{x_f}$, the flow runs in $x_f$, and integrating it along the Lorentzian segment reproduces the time integrals of the main text. For the contact and exchange terms its initial data at $x_f=0$ are the coefficients with the final slice at the throat, i.e.\ the Euclidean values prepared by the cap. The homogeneous source and the constraint-induced part of $\mathcal V_{abcd}$ contain inverse powers of $\pi_q\propto x_f$ and are singular at $x_f=0$, where the two saddles merge; there the per-saddle expansion is replaced by the uniform (Airy) form of $\Psi$.

\section{The scale-factor dynamics}
\label{sec:q_propagator}

Write $q=\qb+Q$, where the background $\qb$ carries all the boundary data, the Neumann condition~\eqref{eq:neuman_condition}, $\dot{\qb}(0)=2\ii N_c$, and $q(1)=q_f$. At quartic order, the only couplings of $Q$ are its kinetic term and the vertex $\frac{\Mp^2\qb}{4N_c}Q\sum_a\dot h_a^2$. The potential is linear in $q$, $N_c\hat R[\rho\,\ee^h]$ does not depend on $q$, and the bilinears of $Q$ with the constraint fields vanish by orthogonality on $S^3$ ($L=0$ against $L\ge2$). Hence
\begin{equation}
S_Q=\int_0^1\!\dd t\,\Big[-\frac{3\kappa}{2N_c}\dot Q^2+J_QQ\Big],\qquad J_Q=\frac{\Mp^2}{4N_c}\,\qb\sum_a\dot K_a^2h_a^2 .
\end{equation}
Its variation gives $\frac{3\kappa}{N_c}\ddot Q=-J_Q$ and the boundary term $-\frac{3\kappa}{N_c}[\dot Q\,\delta Q]_0^1$, which vanishes for $\dot Q(0)=0$ (fixed $\pi_q$) and $Q(1)=0$ (fixed $q_f$). The Green's function therefore obeys
\begin{equation}
-\frac{3\kappa}{N_c}\,\partial_t^2G_Q(t,t')=\delta(t-t'),\qquad \partial_tG_Q\big|_{t=0}=0,\qquad G_Q\big|_{t=1}=0 .
\end{equation}
With the homogeneous solutions $u_1=1$ (Neumann at $t=0$) and $u_2=1-t$ (Dirichlet at $t=1$), $G_Q=A\,u_1(t_<)\,u_2(t_>)$, and the jump condition fixes $A=N_c/3\kappa$:
\begin{equation}\label{eq:GQapp}
G_Q(t,t')=\frac{N_c}{3\kappa}\big(1-\max(t,t')\big),\qquad \dot Q(t)=-\frac{N_c}{3\kappa}\int_0^t\!J_Q .
\end{equation}
Boundary conditions on $Q(t)$ are $\dot{Q}(0)=0,Q(1)=0$.
On shell, $S_Q=\frac12\int J_QQ=\frac12\iint J_QG_QJ_Q$, the last term of~\eqref{eq:Siter}.

\section{Tensor structure of vertices}
\label{sec:vertices_appendic}

In this appendix, we give the angular couplings of the cubic and quartic vertices. They are real and time independent, and contain only spatial derivatives on $S^3$. $C_{abc}$ and $D_{abcd}$ are fully symmetric, while $V^K_{ab|cd}$ is symmetric within each pair and under the exchange of the two pairs. Substituting $h=\sum_ah_aG^a(\mathbf x)$, we obtain the couplings of the cubic vertex, which also enters the exchange diagrams, and of the spatial and kinetic quartic vertices
\begin{gather}
C_{abc}=\frac{\partial^3}{\partial s_a\partial s_b\partial s_c}\int\!\sqrt\rho\,\Lc_3\Big[\textstyle\sum_rs_rG^r\Big],\qquad
D_{abcd}=\frac{\partial^4}{\partial s_a\cdots\partial s_d}\int\!\sqrt\rho\,\Big[P_4+\tfrac1{24}(h\cdot h)^2\Big]_{h=\sum s_rG^r},\notag\\
V^K_{ab|cd}=-\tfrac1{24}\int\!\sqrt\rho\,\big\{\Tr([G^a,G^c][G^b,G^d])+\Tr([G^a,G^d][G^b,G^c])\big\}.
\label{eq:couplings}
\end{gather}
Here $\Lc_3=\tfrac14h^{ij}\Db_jh^{km}(\Db_ih_{km}-2\Db_mh_{ik})-\tfrac13\Tr h^3$ is the cubic density of~\eqref{eq:Squartic}. To define the vertices for the constraint sector, we define the bilinear densities of two TT harmonics,
\begin{align}
\mathcal S^{\alpha}_{ab}&=-\tfrac14\Big(\Db_kG^a_{ij}\,\Db_kG^b_{ij}+2\,G^a_{ij}G^b_{ij}\Big), &
\mathcal S^{\dot\alpha}_{ab}&=-\tfrac14\,G^a_{ij}G^b_{ij},\notag\\
\mathcal J_{ab,l}&=-\tfrac12\Big(\Db_i[G^a,G^b]_{il}+G^b_{ik}\,\Db_lG^a_{ik}\Big), &
\mathcal S^{\psi}_{ab}&=\Db^l\mathcal J_{ab,l},\label{eq:Sdens}
\end{align}
which are the graviton energy density (gradient plus curvature, and kinetic) and momentum density with $h\to G^a$ and $\dot h\to G^b$.  Let $P_{\ge2}$ project onto scalar or vector harmonics with $l\ge2$, and let $\mathcal J^T_{ab}$ be the transverse part of $\mathcal J_{ab}$. Then
\begin{align}
E^{XY}_{ab|cd}&=\int\!\sqrt\rho\;\mathcal S^X_{ab}\,\Big[P_{\ge2}\,(\Db^2+3)^{-1}\Big]\,\mathcal S^Y_{cd},\qquad X\in\{\alpha,\dot\alpha\},\ Y\in\{\alpha,\dot\alpha,\psi\},\notag\\
E^{\psi\psi}_{ab|cd}&=\int\!\sqrt\rho\;\mathcal S^\psi_{ab}\,\Big[P_{\ge2}\,(-\Db^2)^{-1}(\Db^2+3)^{-1}\Big]\,\mathcal S^\psi_{cd},\label{eq:EinG}\\
E^{\beta\beta}_{ab|cd}&=-\int\!\sqrt\rho\;\mathcal J^{T}_{ab,i}\,\Big[P_{\ge2}\,(\Db^2+2)^{-1}\Big]\,\mathcal J^{T}_{cd,i}.\notag
\end{align}
On scalar harmonics $\mathsf S^u$ of level $L_u$, with $\lambda_u=L_u(L_u+2)$, $(\Db^2+3)^{-1}\to1/(3-\lambda_u)$ and $(-\Db^2)^{-1}\to1/\lambda_u$; on transverse vector harmonics $V^v$ of level $L_v$, $(\Db^2+2)^{-1}\to-1/[(L_v-1)(L_v+3)]$. With the overlaps $C^X_{u|ab}=\int\!\sqrt\rho\,\mathsf S^u\mathcal S^X_{ab}$ and $C^\beta_{v|ab}=\int\!\sqrt\rho\,V^v\!\cdot\mathcal J^T_{ab}$, the couplings become finite sums,
\begin{equation}\label{eq:EXY}
E^{XY}_{ab|cd}=\sum_{L_u\ge2}\frac{C^X_{u|ab}C^Y_{u|cd}}{3-\lambda_u},\qquad
E^{\psi\psi}_{ab|cd}=\sum_{L_u\ge2}\frac{C^\psi_{u|ab}C^\psi_{u|cd}}{\lambda_u(3-\lambda_u)},\qquad
E^{\beta\beta}_{ab|cd}=\sum_{L_v\ge2}\frac{C^\beta_{v|ab}C^\beta_{v|cd}}{(L_v-1)(L_v+3)},
\end{equation}
with $L\le\min(l_a+l_b,l_c+l_d)$ by the selection rules. The projector removes $L=0$ (the lapse and $Q$ sector) and the gauge directions at $L=1$.
For $|l_a-l_b|=1$ the $L=1$ scalar block adds
$\Delta V^{\rm con}_{abcd}=\tfrac{1}{24}\sum_\sigma E^{(1)}_{ab|cd}\,\tilde I^{[2]}$,
$E^{(1)}_{ab|cd}=\sum_m C^{\psi}_{ab,m}C^{\psi}_{cd,m}$; it vanishes for all
configurations evaluated in this paper.


\section{Flat-slicing limit of the exchange term}
\label{sec:exch_flat}

We check the late-time kernel~\eqref{eq:late_limit_exchange} by taking $n_r=Rk_r$, $R\to\infty$, at fixed $H$ and positive $k_r,s\equiv k_e$. This is the spatially flat de Sitter limit, not the Minkowski limit $H\to0$. Set $k_T=k_a+k_b+k_c+k_d$, $E_L=k_a+k_b+s$, $e_2^L=k_ak_b+(k_a+k_b)s$, $e_3^L=k_ak_bs$, with right-vertex quantities obtained by $(a,b)\leftrightarrow(c,d)$. For each vertex, with $E$, $e_2$, $e_3$ its total energy and symmetric polynomials, the coefficients of~\eqref{eq:I3N} give
\begin{equation}
 q_1=2R\alpha+O(1),\quad q_2=R^2\beta+O(R),\qquad
 \alpha=\frac{e_2}{E}+\frac{e_3}{E^2},\quad\beta=\frac{e_3}{E}.
\end{equation}
Since $Q(-1)=4$, the variable $\hat y=R(1+w)$ gives $A_n\to2+k\hat y$, $A_{-e}\to2-s\hat y$ and $Q\to4+2\alpha\hat y+\beta\hat y^2$. Define
\begin{equation}
 \sum_{j=0}^{5}c_j^L x^j=(1-sx)(1+k_cx)(1+k_dx)(1+\alpha_Lx+\beta_Lx^2),
 \qquad c_j^R=c_j^L\big|_{(a,b)\leftrightarrow(c,d)}.
\end{equation}
With $x=\hat y/2$, the Taylor coefficients in~\eqref{eq:exchage_integral_total} obey $\rho_j=R^j2^{5-j}(c_j^L+c_j^R)+O(R^{j-1})$. Using $p+j=Rk_T/2+O(1)$ in~\eqref{eq:late_limit_exchange}, we obtain
\begin{align}
 M_2&=16R^2\mathcal B+O(R),\notag\\[-3pt]
 \mathcal B&=\alpha_L\alpha_R+\beta_L+\beta_R-2s(\alpha_L+\alpha_R)+2s^2
 -\sum_{v=L,R}\left(\frac{c_3^v}{k_T}+\frac{c_4^v}{k_T^2}+\frac{2c_5^v}{k_T^3}\right).
\end{align}
Direct substitution gives $\mathcal B=2s^3f_{(2,2)}^{(s)}$, where, writing $A=k_ak_b$ and $B=k_ck_d$,
\begin{align}
 f_{(2,2)}^{(s)}={}&\frac1{k_T}-\frac{s^2}{k_TE_LE_R}
 +\frac{sA}{k_TE_L^2E_R}+\frac{sB}{k_TE_LE_R^2}
 +\frac{2sAB}{k_T^2E_L^2E_R^2}\notag\\
 &-\frac{s(A+B)}{k_T^2E_LE_R}
 +\frac{A}{k_T^2E_L}+\frac{B}{k_T^2E_R}
 +\frac{2AB}{k_T^3E_LE_R}.
\end{align}
This is the exchange form factor of Ref.~\cite{Bonifacio:2022vwa} (see their eq.~(2.41)). Since $n_e\lambda_e=R^3s^3+O(R)$,
\begin{equation}
 \displaystyle\lim_{R\to\infty}R\!\left[\lim_{w_f\to-1}I_{ab|cd;e}\right]
 =-\frac{\ii\mathcal B}{2H^2s^3}=-\frac{\ii}{H^2}f_{(2,2)}^{(s)}.
\end{equation}
The limit is taken after the late-time limit; it checks the radial kernel, with angular tensors factored out.


\section{Time integrals of the constraint vertex}
\label{app:conintegrals}
In this appendix we evaluate, at the Hartle--Hawking saddle $N_+=(x_f-\ii)/H^2$, the six time integrals of the constraint-induced quartic vertex and take their flat slicing limit. These are
\begin{equation}\label{eq:Ieff}
\begin{aligned}
I^{[0]}_{abcd}&=\int_0^1\!\dd t\,\frac{N_c^3}{2\dot{\qb}^2}\,K_aK_bK_cK_d, &
I^{[1]}_{abc|d}&=-\int_0^1\!\dd t\,\frac{N_c\qb}{2\dot{\qb}}\,K_aK_bK_c\dot K_d,\\
I^{[2]}_{ab|cd}&=\int_0^1\!\dd t\,\frac{N_c\qb^2}{\dot{\qb}^2}\,K_aK_b\dot K_c\dot K_d, &
\tilde I^{[2]}_{ab|cd}&=\int_0^1\!\dd t\,\frac{\qb^2}{N_c}\,K_a\dot K_bK_c\dot K_d,\\
I^{[3]}_{ab|cd}&=-\int_0^1\!\dd t\,\frac{\qb^3}{2N_c\dot{\qb}}\,\dot K_a\dot K_bK_c\dot K_d, &
I^{[4]}_{abcd}&=\int_0^1\!\dd t\,\frac{\qb^4}{2N_c\dot{\qb}^2}\,\dot K_a\dot K_b\dot K_c\dot K_d .
\end{aligned}
\end{equation}
The superscript counts the time derivatives. At the saddle $\nu=1$, and we use
\begin{equation}
w=\frac{1+\ii s}{1-\ii s},\qquad s=H^2N_+t+\ii .
\end{equation}
The south pole, the throat, the final slice and future infinity sit at $w=0,\ 1,\ w_f=\ee^{2\ii\vartheta_f}$ and $-1$. The background and the measure are rational in $w$:
\begin{equation}
\qb=\frac{4w}{H^2(1+w)^2},\qquad \dot{\qb}=2\ii N_+\,\frac{1-w}{1+w},\qquad \dd t=-\frac{2\ii\,\dd w}{H^2N_+(1+w)^2}.
\end{equation}
The modes are those of the main text. With $F_n=\frac12w^{(n-1)/2}(\alpha_n+\beta_nw)$, $\alpha_n=n+1$ and $\beta_n=n-1$,
\begin{equation}
K_a=\frac{F_{n_a}(w)}{F_{n_a}(w_f)},\qquad \dot K_a=\ii N_+H^2D_a(w),\qquad D_a=\frac{\lambda_a\,w^{(n_a-3)/2}(1+w)^3}{8F_{n_a}(w_f)},\qquad \lambda_a=n_a^2-1 .
\end{equation}

\paragraph{The integrals in $w$.} Substituting, every power of $N_+$ cancels:
\begin{equation}\label{eq:Iw}
\begin{aligned}
I^{[0]}&=\frac{\ii}{4H^2}\int_0^{w_f}\!\frac{\dd w\,K_aK_bK_cK_d}{(1-w)^2}, &
I^{[1]}&=\frac{2\ii}{H^2}\int_0^{w_f}\!\frac{\dd w\,w\,K_aK_bK_cD_d}{(1-w)(1+w)^3},\\
I^{[2]}&=-\frac{8\ii}{H^2}\int_0^{w_f}\!\frac{\dd w\,w^2K_aK_bD_cD_d}{(1+w)^4(1-w)^2}, &
\tilde I^{[2]}&=\frac{32\ii}{H^2}\int_0^{w_f}\!\frac{\dd w\,w^2K_aD_bK_cD_d}{(1+w)^6},\\
I^{[3]}&=-\frac{32\ii}{H^2}\int_0^{w_f}\!\frac{\dd w\,w^3D_aD_bK_cD_d}{(1+w)^7(1-w)}, &
I^{[4]}&=\frac{64\ii}{H^2}\int_0^{w_f}\!\frac{\dd w\,w^4D_aD_bD_cD_d}{(1+w)^8(1-w)^2}.
\end{aligned}
\end{equation}

\paragraph{Reduction.} Each undifferentiated leg contributes $w^{(n-1)/2}$ times one linear factor $(\alpha_n+\beta_nw)$. Each differentiated leg contributes $\lambda_n\,w^{(n-3)/2}(1+w)^3$. The powers of $w$ always combine into $w^{l_T/2}$, with $l_T=\sum_r(n_r-1)$. The factors $(1+w)^3$ cancel all powers of $1+w$ in the denominators, so no singularity remains at future infinity. Every integral therefore takes the form
\begin{equation}\label{eq:Iexplicit}
I^{[X]}=\frac{\ii\,c_X}{H^2\prod_rF_{n_r}(w_f)}\sum_{j=0}^{d_X}e^X_j\,\mathcal J^{(k_X)}_{l_T/2+j}(w_f),\quad
\Pi_X(w)\equiv\sum_{j=0}^{d_X}e^X_jw^j,\quad
\mathcal J^{(k)}_p(w)\equiv\int_0^w\!\dd x\,\frac{x^p}{(1-x)^k},
\end{equation}
with the table~\ref{tab:Idata}.

\begin{table}[h]
\centering\small
\renewcommand{\arraystretch}{1.2}
\begin{tabular}{lcccc}
\hline
 & $c_X$ & $\Pi_X(w)$ & $k_X$ & $d_X$\\\hline
$I^{[0]}_{abcd}$ & $\frac1{64}$ & $\prod_{r=a,b,c,d}(\alpha_r+\beta_rw)$ & 2 & 4\\
$I^{[1]}_{abc|d}$ & $\frac{\lambda_d}{32}$ & $\prod_{r=a,b,c}(\alpha_r+\beta_rw)$ & 1 & 3\\
$I^{[2]}_{ab|cd}$ & $-\frac{\lambda_c\lambda_d}{32}$ & $(1+w)^2\prod_{r=a,b}(\alpha_r+\beta_rw)$ & 2 & 4\\
$\tilde I^{[2]}_{ab|cd}$ & $\frac{\lambda_b\lambda_d}{8}$ & $\prod_{r=a,c}(\alpha_r+\beta_rw)$ & 0 & 2\\
$I^{[3]}_{ab|cd}$ & $-\frac{\lambda_a\lambda_b\lambda_d}{32}$ & $(1+w)^2(\alpha_c+\beta_cw)$ & 1 & 3\\
$I^{[4]}_{abcd}$ & $\frac{\lambda_a\lambda_b\lambda_c\lambda_d}{64}$ & $(1+w)^4$ & 2 & 4 \\\hline
\end{tabular}
\caption{Data of the reduction of eq. ~\eqref{eq:Iexplicit}.}
\label{tab:Idata}
\end{table}
For all $k$ and $p$, the integral evaluates to
\begin{equation}\label{eq:Jhyp}
\mathcal J^{(k)}_p(w)=\int_0^w\!\dd x\,\frac{x^p}{(1-x)^k}
=\frac{w^{p+1}}{p+1}\;{}_2F_1(k,p+1;p+2;w).
\end{equation}
For integer $p$ the integrals are elementary,
\begin{equation}\label{eq:Pexplicit}
\mathcal J^{(0)}_p=\frac{w^{p+1}}{p+1},\qquad
\mathcal J^{(1)}_p=-\ln(1-w)-\sum_{m=1}^{p}\frac{w^m}{m},\qquad
\mathcal J^{(2)}_p=\frac{w^p}{1-w}+p\ln(1-w)+p\sum_{m=1}^{p-1}\frac{w^m}{m},
\end{equation}
and for half-integer $p$ (odd $l_T$) the substitution $x=u^2$ gives polynomials in $u$ plus ${\rm artanh}\,u$ terms. Each $I^{[X]}$ is therefore a polynomial in $w_f$ (or $u_f=\ee^{\ii\vartheta_f}$) with rational coefficients, plus throat terms, $\ln(1-w_f)$ and $1/(1-w_f)$, which come from the zero of $\dot{\qb}$ at the throat, $w=1$. They are finite at late times, $w_f\to-1$. In $V^{\rm con}_{abcd}$ the logarithms cancel, because at the saddle the full constraint integrand has zero residue at the throat, so the constraint contribution is rational in $w_f$. The remaining poles at $w_f=1$ reflect the breakdown of the uniform-volume gauge where $\dot{\qb}=0$. They matter only when the final slice approaches the throat, $x_f\to0$, where the two saddles merge.

The three integrals that contain a momentum density reduce to the time integrals of the lapse- and shift-induced terms of~\cite{Bonifacio:2022vwa}, (see their eq.(3.18), (3.17) and (3.16)):
\begin{equation}
\begin{aligned}
I^{[1]}_{abc|d}&\to-\frac{\ii R}{4H^2}\,\frac{6k_de_4+2k_d^2k_T^3-3k_d^3k_T^2+2k_d^2k_Te_2+2k_d^4k_T}{k_T^4},\\
I^{[3]}_{ab|cd}&\to\frac{\ii R^3}{2H^2}\,\frac{k_a^2k_b^2k_d^2\,(k_T+3k_c)}{k_T^4},\qquad
\tilde I^{[2]}_{ab|cd}\to-\frac{\ii R^3}{H^2}\,\frac{k_b^2k_d^2\big[k_T^2+k_T(k_a+k_c)+2k_ak_c\big]}{k_T^3}.
\end{aligned}
\end{equation}
The corrections are of relative order $R^{-2}$. The other three, $I^{[0]},I^{[2]},I^{[4]}$, come with $E^{\alpha\alpha},E^{\alpha\dot\alpha},E^{\dot\alpha\dot\alpha}$: the lapse is sourced by the energy density through $(\bar D^2+3)^{-1}$. This is a curvature effect. On flat slices the momentum constraint alone fixes $\alpha$, because $\partial^j(\partial_i\partial_j\psi-\delta_{ij}\partial^2\psi)=0$, whereas on $S^3$ the same combination equals $2\bar D_i\psi$. Including their couplings, these three terms are suppressed by $R^{-2}$ relative to the others, consistent with their absence in flat slicing.


\section{Generalization to \texorpdfstring{$n$}{n}-point contact coefficients}
\label{sec:npoint}

\begin{figure}[hbtp]
    \centering
    \includegraphics[width=0.4\linewidth]{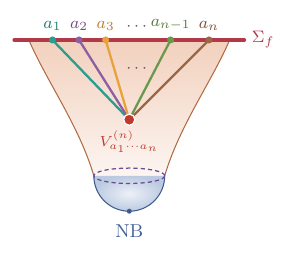}
    \caption{$n$-point contact tree-level wave function coefficient}
    \label{fig:npoint}
\end{figure}
Consider an $m$-leg spatial vertex without time derivatives,
normalized by
\begin{equation}
 S_m^{\rm sp}
 =\frac{M_{\rm Pl}^2}{2m!}
 \sum_{a_1,\ldots,a_m}V^{(m)}_{a_1\cdots a_m}
 \int_0^1 N_c\,dt\,\prod_{r=1}^m h_{a_r}(t).
 \label{eq:G_vertex_normalization}
\end{equation}
We evaluate its single-vertex contribution directly at the no boundary saddles, eq. (\ref{eq:saddles}).
Writing $l_r=n_{a_r}-1$, $l_T=\sum_r l_r$, and $p=l_T/2$,
the regular modes and measure are
\begin{equation}
 \begin{aligned}
 A_r(w)&=l_r+2+l_rw,
 &F_r(w)&=\frac12 w^{l_r/2}A_r(w),\\
 K_r(w)&=\frac{F_r(w)}{F_r(w_{f,\sigma})},
 &N_\sigma\,dt&=-\frac{2i\,dw}{H^2(1+w)^2},
 \qquad w_{f,\sigma}=e^{2i\sigma\vartheta_f}.
 \end{aligned}
 \label{eq:G_saddle_modes}
\end{equation}
Here $\vartheta_f=\arctan x_f$, the south pole is $w=0$,
and powers of $w$ are continued along the corresponding
saddle contour.

Define the elementary symmetric polynomials of the levels by
\[
 e_0=1,\qquad
 e_k=\sum_{1\le r_1<\cdots<r_k\le m}
 l_{r_1}\cdots l_{r_k},
 \qquad e_1=l_T=2p.
\]
The time integral becomes
\begin{equation}
\begin{split}
 \mathcal I_m^{(\sigma)}
 \equiv&\int_0^1 N_\sigma\,dt\,\prod_{r=1}^m K_r
 \\=
 &-\frac{2i}
 {H^2w_f^p\prod_r A_r(w_f)}
 \int_0^{w_f}dw\,
 \frac{w^p}{(1+w)^2}
 \sum_{k=0}^m2^{m-k}e_k(1+w)^k,
 \quad w_f=w_{f,\sigma}.
 \end{split}
 \label{eq:G_contact_integral}
\end{equation}
The potentially logarithmic terms combine into a total
derivative:
\[
 w^p\left[
 \frac{2^m}{(1+w)^2}
 +\frac{2^{m-1}e_1}{1+w}
 \right]
 =
 2^m\frac{d}{dw}\left(\frac{w^{p+1}}{1+w}\right).
\]
The remaining terms are finite binomial sums. Their primitives
vanish at the south pole, giving
\begin{equation}
 \mathcal I_m^{(\sigma)}
 =
 -\frac{2iw_{f,\sigma}}
 {H^2\prod_{r=1}^m A_r(w_{f,\sigma})}
 \left[
 \frac{2^m}{1+w_{f,\sigma}}
 +\sum_{k=2}^m2^{m-k}e_k
  \sum_{j=0}^{k-2}
  \binom{k-2}{j}
  \frac{2w_{f,\sigma}^{\,j}}{l_T+2j+2}
 \right].
 \label{eq:G_contact_closed}
\end{equation}
Thus the normalized integral is rational in $w_{f,\sigma}$,
including when $l_T$ is odd.

For $\delta=\pi/2-\vartheta_f\to0$ at fixed levels,
\begin{equation}
 \mathcal I_m^{(\sigma)}
 =\frac{1}{H^2}
 \left[\frac{\sigma}{\delta}-iK_m+O(\delta)\right],
 \quad
 K_m=l_T+1-
 \sum_{k=2}^m
 \frac{(k-2)!\,e_k}
 {\displaystyle\prod_{j=1}^{k-1}(l_T+2j)} .
 \label{eq:G_contact_late}
\end{equation}
In obtaining this expression, we used
\[
 \sum_{j=0}^{k-2}
 \binom{k-2}{j}\frac{(-1)^j}{p+j+1}
 =
 \frac{(k-2)!}{\prod_{j=1}^{k-1}(p+j)}.
\]
With the convention $\psi=-i\Gamma/\hbar$, the contribution
to the wavefunction coefficient is therefore
\begin{equation}
 \begin{aligned}
 \psi_{a_1\cdots a_m}^{(\sigma),{\rm sp}}
 &=-\frac{iM_{\rm Pl}^2}{2\hbar}
 V^{(m)}_{a_1\cdots a_m}\,
 \mathcal I_m^{(\sigma)}
 \\
 &=\frac{M_{\rm Pl}^2}{2\hbar H^2}
 V^{(m)}_{a_1\cdots a_m}
 \left[-\frac{i\sigma}{\delta}-K_m+O(\delta)\right].
 \end{aligned}
 \label{eq:G_contact_coefficient}
\end{equation}
For real couplings and a real harmonic basis,
$\mathcal I_m^{(-)}=-[\mathcal I_m^{(+)}]^*$ and
$\psi^{(-),{\rm sp}}=[\psi^{(+),{\rm sp}}]^*$. In the flat slicing limit, the above computation agrees with \cite{Hillman:2021bnk}.


\section{Homogeneous contribution and Taub--NUT geometry}
\label{sec:taub_nut}
The homogeneous $l=2$ gravitons of one helicity are the anisotropies of Bianchi~IX. This sector closes at tree level and can be solved exactly. It therefore tests every ingredient of the quartic coefficient, including the homogeneous terms of \cref{sec:homog}.

\paragraph{The sector.} In a left-invariant frame on $S^3=SU(2)$, the $l=2$ modes of one helicity transform as $(2,0)$ under $SU(2)_L\times SU(2)_R$. Since $(2,0)\otimes(2,0)=\oplus_{j=0}^{4}(j,0)$, two such modes source only an $l=2$ mode of the same helicity, $(2,0)$; the homogeneous scale factor and lapse, $(0,0)$; and a left-invariant Killing shift, $(1,0)$. No field of the theory transforms as $(3,0)$ or $(4,0)$. For the biaxial configuration $h=b(t)\,{\rm diag}(1,1,-2)$, all commutators $[h,\dot h]$ vanish. Hence the kinetic quartic vertex and the $l\ge2$ constraint vertices do not contribute, and the Killing-shift charge is zero. Milnor's formula~\cite{Milnor:1976} gives $\hat R[\rho\,\ee^h]=8\ee^{-b}-2\ee^{-4b}$, and the action becomes exactly
\begin{equation}\label{eq:BIXaction}
S=\kappa\int_0^1\dd t\Big[(6-6H^2q)N_c-\frac{3\dot q^2}{2N_c}+\frac{3q^2\dot b^2}{2N_c}+N_c\big(8\ee^{-b}-2\ee^{-4b}-6\big)\Big],
\end{equation}
together with the boundary term of the Neumann condition. The potential expands as $8\ee^{-b}-2\ee^{-4b}-6=-12b^2+20b^3-21b^4+O(b^5)$. On this sector the vertices of~\eqref{eq:Squartic} reduce to $-2\Tr h^2$, $-\tfrac{10}{3}\Tr h^3$ and $-\tfrac76\Tr h^4$, which with $\Tr h^2=6b^2$, $\Tr h^3=-6b^3$ and $\Tr h^4=18b^4$ reproduce these three coefficients.

\paragraph{Tree-level prediction.} The normalized harmonic is $G={\rm diag}(1,1,-2)/\sqrt{6V_3}$, so $h_G=\sqrt{6V_3}\,b$, and the quadratic operator of $b$ is $3\kappa\,\mathcal O_{n=3}$. We write the on-shell action as $S_{\rm cl}(b_f)=S_0+S_2b_f^2+S_3b_f^3+S_4b_f^4+\dots$. At $N_+$, the results of the main text give
\begin{equation}\label{eq:BIXpred}
\begin{split}
\frac{S_2}{\kappa}&=\frac{6\,\Gamma_2(n=3)}{\Mp^2}=\frac{12\ii(1+x_f^2)}{H^2(3-\ii x_f)},\qquad
\frac{S_3}{\kappa}=20\,I_{GGG},\\
\frac{S_4}{\kappa}&=-21\,I_{GGGG}-600\,I_{GG|GG;G}+\frac{S_4^{Q}+S_4^{N}}{\kappa}.
\end{split}
\end{equation}
Here $I_{GGG}$, $I_{GGGG}$ and $I_{GG|GG;G}$ are the cubic, quartic contact and exchange integrals,~\eqref{eq:Gamma3}, \eqref{eq:quartic_time_integral} and~\eqref{eq:exchage_integral_total}, with all legs and the internal line at $n=3$. The factors $20$ and $-21$ are the cubic and quartic coefficients of the potential. The factor $600=(60)^2/(2\cdot3)$ comes from the source $J=60\kappa N_cK^2b_f^2$ and the propagator $G/3\kappa$ of $b$. The homogeneous pieces follow from~\eqref{eq:double_integral} and~\eqref{eq:lapse}:
\begin{equation}\label{eq:BIXhom}
\frac{S_4^{Q}}{\kappa}=\frac{3N_c}{2}\int_0^1\!\dd\tau\,\Big[\int_0^\tau\!\dd t\,\frac{\qb\dot K^2}{N_c}\Big]^2,\qquad
\frac{S_4^{N}}{\kappa}=-\frac{1}{24H^2x_f}\Big(\frac{\partial_{N_c}S_2}{\kappa}\Big)^2,
\end{equation}
where we used $S_0''(N_+)=12\kappa H^2x_f$. By the Hellmann--Feynman theorem,
\begin{equation}\label{eq:BIXdS2}
\frac{\partial_{N_c}S_2}{\kappa}=\int_0^1\!\dd t\Big[-\frac{3\qb^2\dot K^2}{2N_c^2}-12K^2+\frac{3\qb\dot K^2}{N_c}\,\partial_{N_c}\qb\Big],\qquad
\partial_{N_c}\qb=2(t-1)\big[H^2N_c(t+1)+\ii\big],
\end{equation}
with $\partial_{N_c}\qb$ taken at fixed $q_f$.

\paragraph{Nonlinear check.} The equations of motion of~\eqref{eq:BIXaction} are
\begin{equation}\label{eq:BIXeom}
\ddot q=2H^2N_c^2-q\,\dot b^2,\qquad \frac{\dd}{\dd t}\Big(\frac{q^2\dot b}{N_c}\Big)=\frac{N_c}{3}\big(8\ee^{-4b}-8\ee^{-b}\big),
\end{equation}
with $\dot q(0)=2\ii N_c$, $q(1)=q_f$ and $b(1)=b_f$. At the $b_f$-dependent lapse saddle the Hamiltonian constraint holds, and with the Neumann condition it selects $q(0)=0$. Near the nut $q\simeq2\ii N_ct$, and regularity of $b$ requires $V'(b(0))=0$, i.e.\ $b(0)=0$. We integrate from $t=0$ with $q=2\ii N_ct+H^2N_c^2t^2+\dots$ and $b=\dot b(0)\,t+\dots$, and solve for $(N_c,\dot b(0))$ by Newton iteration. We then extract $S_2,S_3,S_4$ from a Cauchy integral of $\partial S_{\rm cl}/\partial b_f=3\kappa q_f^2\dot b(1)/N_c$ on a circle in the complex $b_f$ plane. The lapse shift and the scale-factor back-reaction are thus included automatically. \Cref{tab:BIX} compares the result with~\eqref{eq:BIXpred}. $S_2$ and $S_3$ agree to $10^{-8}$, and $S_4$ to about $10^{-7}$ in relative terms. Without $S_4^Q+S_4^N$, the prediction for $S_4$ is off by $O(1)$.

\begin{table}[h]
\centering
\renewcommand{\arraystretch}{1.25}
\begin{tabular}{c|c|c|c}
\hline
$x_f$ & $S_4/\kappa$, eq.~\eqref{eq:BIXpred} & $S_4/\kappa$, nonlinear & without $S_4^Q+S_4^N$\\
\hline
$0.5$ & $-0.2263325+1.5173784\,\ii$ & $-0.2263327+1.5173783\,\ii$ & $\phantom{-}0.0439+1.3391\,\ii$\\
$1$   & $-0.1622400+2.2723200\,\ii$ & $-0.1622401+2.2723199\,\ii$ & $\phantom{-}0.2006+2.0879\,\ii$\\
$2$   & $\phantom{-}1.2207475+5.6048054\,\ii$ & $\phantom{-}1.2207475+5.6048054\,\ii$ & $\phantom{-}1.9027+5.5918\,\ii$\\
\hline
\end{tabular}
\caption{Quartic coefficient of the biaxial Bianchi~IX sector at $N_+$, with $H=1$. Second column: tree-level prediction~\eqref{eq:BIXpred}. Third column: full nonlinear no-boundary solution. Fourth column: prediction without the scale-factor and lapse pieces.}
\label{tab:BIX}
\end{table}

\paragraph{Late times and Taub--NUT.} At late times every finite part is an exact rational number. With $\mathcal H\equiv h$ the traceless matrix in the left-invariant frame,
\begin{equation}\label{eq:BIXlate}
\frac{\ii S_{\rm cl}}{\hbar}\supset-\frac{\kappa}{\hbar H^2}\Big[\Big(\frac{2\ii}{\delta}+6\Big)\Tr\mathcal H^2+\Big(\frac{10\ii}{3\delta}+18\Big)\Tr\mathcal H^3+\Big(\frac{7\ii}{12\delta}+\frac{21}{4}\Big)(\Tr\mathcal H^2)^2\Big].
\end{equation}
The quartic finite part is the sum of four pieces,
\begin{equation}\label{eq:BIX214}
\frac{21}{4}=\underbrace{\frac{221}{60}}_{\rm contact}+\underbrace{\frac{101}{63}}_{\rm exchange}+\underbrace{\frac{47}{630}}_{Q}\;\underbrace{-\;\frac19}_{\rm lapse}.
\end{equation}
The divergent parts are the local phases. The scale-factor exchange and the lapse shift each carry a divergence $\pm\ii/(54\delta)$, and these cancel. The $1/\delta$ in the quartic term therefore comes from the spatial contact vertex alone, and the exchange is finite. For $\mathcal H=b\,{\rm diag}(1,1,-2)$ the real part is
\begin{equation}\label{eq:BIXTaubNUT}
\begin{split}
\ln|\Psi_+|&\to\frac{\kappa}{\hbar H^2}\big[4-36b^2+108b^3-189b^4+O(b^5)\big]\\
&=\frac{4\kappa}{\hbar H^2}\,\alpha(2-\alpha)+O(b^5),\qquad \alpha=\ee^{-3b}.
\end{split}
\end{equation}
This is minus the analytic continuation $\ell^2\to-1/H^2$ of the renormalized Euclidean action of Taub--NUT--AdS with boundary squashing $\alpha$, $I_{\rm NUT}=(\pi\ell^2/2G)\,\alpha(2-\alpha)$~\cite{Chamblin:1998pz,Bobev:2016sap}, using $4\kappa=\pi/2G$. For small squashing, the regular filling of the squashed sphere is the NUT solution, which is the no-boundary saddle of biaxial Bianchi~IX~\cite{DiazDorronsoro:2018wro,Janssen:2019sex}. Without the homogeneous pieces the quartic coefficient would be $\tfrac{6661}{1260}\neq\tfrac{21}{4}$. The scale factor and the lapse supply exactly the missing $-\tfrac{46}{1260}$.

\paragraph{The quintet and its moments.} The wave function is invariant under the isometries of $S^3$, which act on the frame index of $\mathcal H$. Through quartic order the only invariants of a traceless symmetric $3\times3$ matrix are $\Tr\mathcal H^2$, $\Tr\mathcal H^3$ and $(\Tr\mathcal H^2)^2$, since $\Tr\mathcal H^4=\tfrac12(\Tr\mathcal H^2)^2$. The biaxial result therefore fixes the late-time distribution of the whole quintet of one helicity,
\begin{equation}\label{eq:quintet}
\mathcal P=|\Psi_+|^2\propto\exp\Big\{\lambda_*\Big[-6\Tr\mathcal H^2-18\Tr\mathcal H^3-\frac{21}{4}(\Tr\mathcal H^2)^2+O(\mathcal H^5)\Big]\Big\},\qquad \lambda_*\equiv\frac{2\kappa}{\hbar H^2}.
\end{equation}
Terms coupling the two helicities vanish for the biaxial configuration and are not fixed by this argument. To first order in $1/\lambda_*$, \eqref{eq:quintet} gives
\begin{equation}\label{eq:quintet_moments}
\langle\Tr\mathcal H^2\rangle=\frac{5}{12\lambda_*}\Big[1+\frac{91}{96\lambda_*}+\dots\Big],\qquad
\langle\Tr\mathcal H^3\rangle=-\frac{35}{192\lambda_*^2}+\dots .
\end{equation}
The correction to the variance contains the scale-factor and lapse pieces of~\eqref{eq:BIX214}. The non-zero skewness is the homogeneous analogue of the graviton bispectrum. Since $\Tr\mathcal H^3<0$ for $b>0$, the distribution is skewed towards oblate squashings.


\end{document}